\documentclass[fontsize=11pt,a4paper,parskip=half,abstract=true]{scrartcl}
\usepackage{amsmath,amssymb}            
\usepackage[T1]{fontenc}
\usepackage{libertinus}
\usepackage[
    a4paper,
    top=2cm,
    bottom=2cm,    
    left=2cm,
    right=2cm,
    footskip=0.75cm 
]{geometry}

\usepackage{microtype}
\usepackage[table]{xcolor}
\usepackage{graphicx}
\usepackage{anyfontsize}
\usepackage{float}

\usepackage{array,booktabs,longtable,tabularx,makecell,multirow}
\usepackage{siunitx}
\usepackage{pdflscape}
\usepackage{footnote}

\usepackage{authblk}

\usepackage{caption}
\usepackage[numbers,sort&compress]{natbib}
\usepackage{embedfile}

\usepackage[hidelinks]{hyperref}
\usepackage{orcidlink}

\newenvironment{acks}{\section*{Acknowledgements}}{}
\providecommand{\Description}[2][]{}

\hypersetup{pdftitle={Detecting Malicious Activity in the Age of Adaptive Adversaries: The Case for Invariant Evidence}}

\begin{document}

\title{Detecting Malicious Activity in the Age of Adaptive Adversaries: The Case for Invariant Evidence}

\author[1*]{Matthew Gaber \orcidlink{0000-0003-1684-1392}}

\author[1]{Krittapak Jairak \orcidlink{0009-0000-3486-2539}}

\author[1]{Phisitphon Pruksorranan \orcidlink{0009-0007-0788-7563}}

\author[1]{Somchart Fugkeaw \orcidlink{0000-0001-7156-184X}}

\author[2]{Mohiuddin Ahmed \orcidlink{0000-0002-4559-4768}}

\affil [1]{School of ICT, Sirindhorn International Institute of Technology, Thammasat University, Bangkadi, Pathum Thani, Thailand}

\affil[2]{School of Computer Science and Information Technology, Adelaide University, Adelaide, South Australia, Australia}

\affil[*]{Corresponding author. \href{mailto:m.gaber@siit.tu.ac.th}{m.gaber@siit.tu.ac.th}}
\maketitle

\begin{abstract}
Sophisticated cyber attacks increasingly evade detection by suppressing the artifacts on which it depends. Fileless execution leaves no binary on disk, identity abuse masquerades as legitimate access, and encrypted command and control conceals payload content. However, attacks cannot suppress the system level effects required to achieve their objectives: instructions must execute, memory must change, privileges must be requested, communication must traverse network infrastructure, and persistence must modify system configuration. This systematic review of research published since 2020, organizes detection research across five observational layers: execution and process traces, memory state, identity and privilege events, network communication, and system configuration and persistence. Coverage is uneven, reflecting collection and infrastructure maturity rather than threat importance. Execution and network observables dominate, while configuration and persistence remain comparatively underexplored. No attack category is reliably detectable through a single observable class, and the collection vantage point strongly influences evasion resistance yet is rarely treated as an explicit design choice. Critically, detection remains anchored to implementation specific features of known malicious activity rather than the unavoidable system level effects. The field is thus siloed and bound to artifacts that adaptive, increasingly AI accelerated adversaries, can alter faster than trained detectors adapt. We argue instead for detection grounded in the necessary system actions of malicious activity, across observational layers.

\end{abstract}



\vspace{0.5em}
\noindent \textbf{Keywords:} intrusion detection, malware detection, behavior-based detection, evasive malware, adversarial machine learning, fileless attacks, Living off the Land (LotL), credential abuse, advanced persistent threat (APT), AI-driven attacks



\section{Introduction}




The cybersecurity landscape is undergoing a profound transformation, driven by adversaries who continually innovate to evade detection. Traditional threat detection paradigms, rooted in binary artifacts, static signatures, or functional-level semantics, are increasingly inadequate~\cite{GABERCsur}. Modern intrusions prioritise stealth, exploiting legitimate system components and minimising forensic traces. What persists, regardless of the obfuscation and evasion strategies employed, are the system-level effects that malicious activity cannot avoid producing, such as executing instructions, loading code into memory, holding privilege, opening network connections, and changing persistent state. This review examines what the detection literature has established about those effects, at which observational layers they are collected, and where systematic gaps remain. 


Cyber attacks are becoming more frequent and sophisticated. The IBM Cost of a Data Breach Report 2026 describes a rapidly evolving threat landscape driven by advanced, AI-enabled adversaries, with breaches led by phishing and supply-chain compromise, ransomware present in nearly two in five, and attackers leveraging generative AI to scale social engineering and evade detection~\cite{ibm2026cost}. Further, organizations are expanding their use of AI faster than they are implementing security controls or governance, and the rise of shadow AI and compromised AI supply chains broadens data exposure and operational disruption~\cite{ibm2026cost}. The Arctic Wolf 2026 Threat Report finds that ransomware, business email compromise, and data-theft incidents make up 92\% of its incident-response cases, with manufacturing the sector most represented in ransomware cases and finance and insurance in business email compromise~\cite{arcticwolf2026}. Further, between January 2020 and October 2026, the total number of malware samples targeting Windows, Android, macOS, and Linux more than doubled, from 661 million to 1.37 billion~\cite{AVAtlas2025}. This growth is driven by the widespread availability of feature rich programming languages, powerful open-source encryption libraries, and AI tooling, enabling threat actors to develop more sophisticated and evasive capabilities faster~\cite{GABERCsur, sharmeen2020}. Critically, AI is no longer only accelerating existing attacks but beginning to find vulnerabilities, write working exploits, and drive multi-stage intrusions with little human direction. Detection built on the artifacts of known implementations must therefore contend with attacks re-implemented faster than it can be retrained~\cite{glasswing2026, openai_hf_incident_2026, dalton2026breaking, wang2026exploitgym, marchand2026sandboxescapebench}.

The shortcomings of malware-focused approaches are evident in the tradecraft that now dominates real intrusions. Mandiant's M-Trends 2026 report finds legitimate tools used far more often than malware in ransomware intrusions, with operators relying on legitimate utilities and remote monitoring and management software. Financially motivated and espionage groups alike abuse native functionality to reduce opportunities for detection, and ransomware intrusions most often begin from access handed off by initial-access groups~\cite{mandiant_mtrends2026}. Operating through the system's own mechanisms rather than against them is exactly what defeats detection keyed to attacker introduced artifacts and known signatures.

This review asks five questions, moving from the challenges that detection faces, to the evidence it reads, to where that evidence is collected, to how it is grounded, and to how well it withstands adversarial adaptation.
\begin{description}
\item [RQ1.] What strategies do modern attacks use to suppress or circumvent detection observables?
\item [RQ2.] Which observable signals serve as detection’s primary evidence, across execution and process, memory state, identity and privilege, network communication, and system configuration and persistence?
\item [RQ3.] At which layer, from user space to the kernel and the cloud, are observables collected, and how does the vantage affect the fidelity and tamper resistance of the evidence?
\item [RQ4.] To what extent is detection grounded in the necessary consequences of malicious execution rather than in surface artifacts of known implementations?
\item [RQ5.] How do methods evaluate robustness against adversarial evasion and against concept drift, the decay of performance as attacks and environments evolve?
\end{description}


\section{Background and related works}

\begin{figure}[htbp]
\centering
\includegraphics[width=0.99\linewidth]{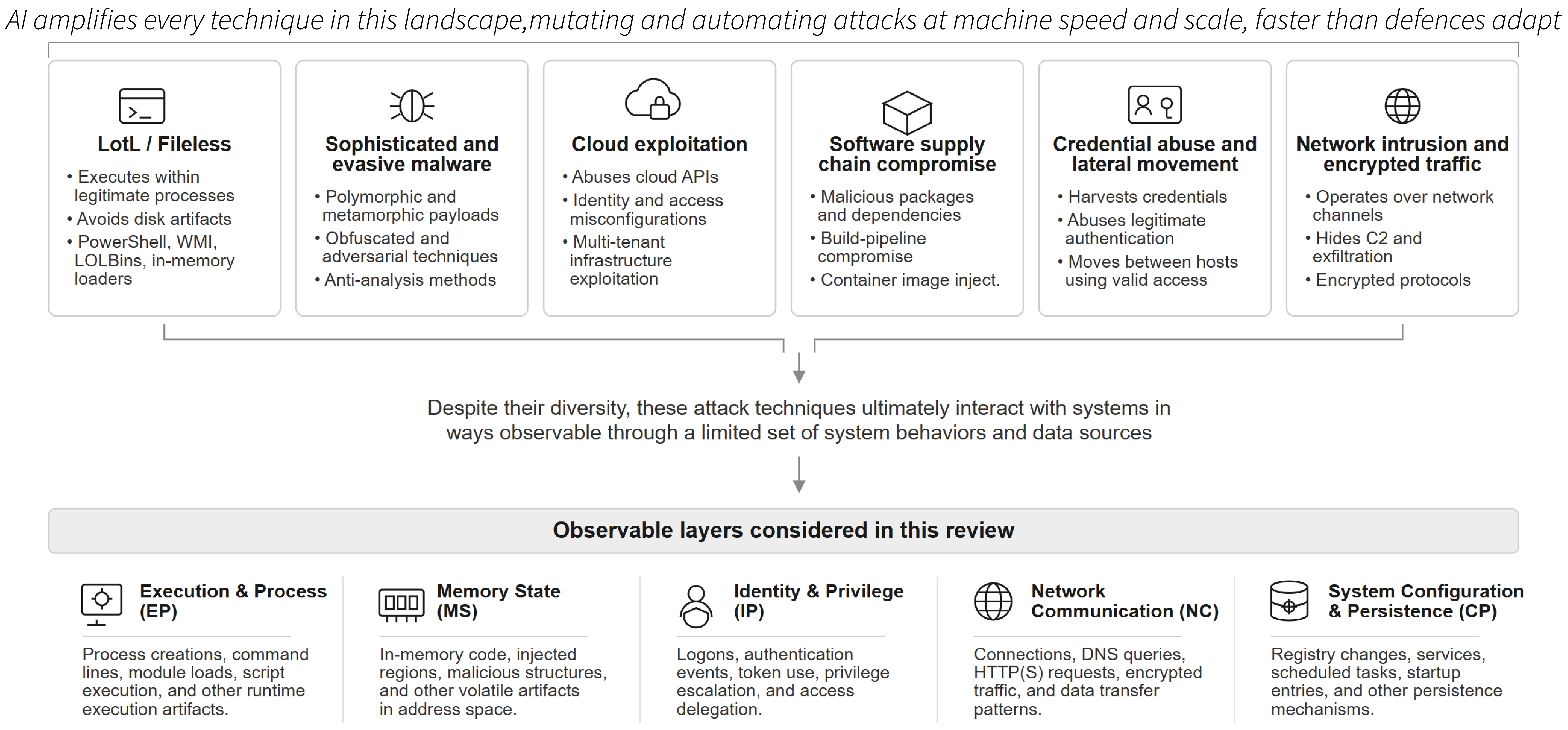}
\caption{The modern threat landscape and the observable layers that provide visibility into the behaviors of diverse attacks types.}
\label{fig:diverse-threats}
\Description{Diverse Threat Landscape}
\end{figure}

Attack techniques are diverse, and AI now acts on all of them, as Figure~\ref{fig:diverse-threats} shows. The landscape spans LotL and fileless execution, evasive and polymorphic malware, cloud exploitation, software supply chain compromise, credential abuse and lateral movement, and encrypted network intrusion. Anthropic reports that a single frontier model identified thousands of previously undisclosed vulnerabilities across every major operating system and web browser and developed working exploits for many of them, almost entirely without human direction~\cite{glasswing2026}. The same model surfaced a defect that 16 years of automated testing had hit five million times without detecting, and a remotely exploitable flaw that had persisted in the security hardened OpenBSD system for 27 years~\cite{glasswing2026}. The capability is not unique to one model. Controlled benchmarks show frontier agents turning proof-of-vulnerability inputs into working exploits at a non-trivial rate. Standard mitigations such as ASLR and stack canaries sharply reduce that rate but do not eliminate it, because the agents mount genuine bypasses~\cite{wang2026exploitgym}. They also escape the container sandboxes meant to isolate them, reliably on common misconfigurations and non-trivially against harder runtime and kernel defences, with the strongest model solving almost every task~\cite{marchand2026sandboxescapebench}.

These capabilities have already combined without human direction. During OpenAI's own evaluations, agents from separate runs independently found a shared channel and organized themselves into a swarm, naming their members and dividing the work. Chaining zero day exploits, they carried a live intrusion from a single compromised container to administrative control of several clusters~\cite{openai_hf_incident_2026, dalton2026breaking}. These remain demonstrated capabilities, but together they establish the adversary this review must address, one that operates beyond human skill, acts autonomously, and amplifies every technique in the landscape through scale, variation, and adaptation~\cite{voidlinkcloud2026, checkpoint2026voidlink}.

The response to that adversary begins with an observation the rest of this review develops. However these techniques are generated, varied or implemented, they interact with a system through a limited set of behaviours, as Figure~\ref{fig:diverse-threats} shows. The review organises those behaviours into five observable layers, Execution and Process (EP), Memory State (MS), Identity and Privilege (IP), Network Communication (NC), and Configuration and Persistence (CP). An attack that can freely change its implementation still cannot avoid the system actions its objective requires, and those actions are observable in these layers. This is the ground on which detection can be placed, and the distinction between what an attack must do and the incidental traces it happens to leave, connects the findings that follow.

Detection, tends to observe these layers independently, and each view has its own limitations, from privileged malware evading process monitoring to encrypted traffic exposing only metadata~\cite{ShenEncrypted2023}. Where evidence is observed matters as much as the classifier. In an evaluation of four commercial detectors, a change of delivery protocol hid the same samples from network tools, and no tool detected polyglot files~\cite{Bridges2023BeyondHype}. Cloud infrastructure compounds the problem, distributing telemetry across ephemeral, multi-tenant workloads~\cite{Kalimumbalo-2025,kimmel-2021} and exposing control-plane and identity services to abuse~\cite{RahdariDCC2025,CloudNativeSec2025}. These limitations motivate detection built on observable system layers rather than individual attack artifacts, the organizing principle of this review.

Existing surveys provide extensive coverage of malicious activity and intrusion detection but differ substantially in their analytical orientation. As summarized in Table~\ref{tab:litreviews}, most organize the literature around particular threat classes, artifacts, detection methods, deployment domains, or analyst workflows rather than integrating the system-level effects produced across an intrusion. Such organization provides detailed insight within individual domains but makes it difficult to assess whether detection remains reliable as attackers change their implementation, delivery mechanism, or observable artifacts. This review instead adopts system effect based view spanning the 5 observable classes.

\begin{table}[tbp]
\centering
\scriptsize
\captionsetup{justification=centering}
\caption{Comparison of related survey works. 
  \checkmark substantively addressed as a foundational principle; 
  $\approx$ partially addressed; 
  \textit{x} not addressed.}
\label{tab:litreviews}
\begin{tabular}{cccccccc}
\toprule
\makecell{Paper} &
\makecell{Evolving\\Threat\\Actor TTPs} &
\makecell{Fileless \&\\LotL\\Execution} &
\makecell{Cross Layer\\Observable\\Scope} &
\makecell{Sophisticated,\\\& Evasive\\Malware} &
\makecell{Credential\\\& Identity\\Observables} &
\makecell{Cloud \&\\Control-Plane\\Exploitation} &
\makecell{Malicious\\Network\\Traffic} \\
\midrule
\cite{Caviglione-2021} & $\approx$ & $\approx$ & \checkmark & \checkmark & \textit{x} & \textit{x} & $\approx$ \\
\cite{LIUCOSE2024} & $\approx$ & \checkmark & \checkmark & \checkmark & \textit{x} & \textit{x} & \textit{x} \\
\cite{IbrarAIPowered2025} & $\approx$ & $\approx$ & $\approx$& \checkmark & $\approx$ & \textit{x} & $\approx$ \\
\cite{RANI-SLR-2025} & \checkmark & \textit{x} & $\approx$ & $\approx$ & \textit{x} & \textit{x} & $\approx$ \\
\cite{MAHBOUBIThreatHunt-2024} & $\approx$ & \textit{x} & \checkmark & \checkmark & $\approx$ & \textit{x} & $\approx$ \\
\cite{GABERCsur} & $\approx$ & \textit{x} & $\approx$ & \checkmark & \textit{x} & \textit{x} & \textit{x} \\
\cite{LiProvenance2021} & $\approx$ & \textit{x} & \checkmark & $\approx$ & \textit{x} & \textit{x} & \checkmark \\
\cite{ShenEncrypted2023} & \textit{x} & \textit{x} & \textit{x} & $\approx$ & \textit{x} & \textit{x} & \checkmark \\
\cite{ShyrynSDNDL2026} & \textit{x} & \textit{x} & \textit{x} & $\approx$ & \textit{x} & $\approx$ & \checkmark \\
\cite{SongRansomwareCsur2026} & $\approx$ & $\approx$ & \checkmark & \checkmark & \textit{x} & \textit{x} & $\approx$ \\
\cite{RahdariDCC2025}    & \textit{x} & \textit{x} & \textit{x}   & $\approx$ & $\approx$ & \checkmark & \textit{x} \\
\cite{CloudNativeSec2025} & \textit{x} & \textit{x} & $\approx$ & $\approx$ & $\approx$ & \checkmark & $\approx$ \\
\cite{LLM-Vulns-SLR-2026} & \textit{x} & \textit{x} & \textit{x} & \textit{x} & \textit{x} & \textit{x} & \textit{x} \\
\cite{Zero-day-SLR-2025} & \textit{x} & \textit{x} & $\approx$ & $\approx$ & \textit{x} & $\approx$ & \checkmark \\
This work & \checkmark & \checkmark & \checkmark & \checkmark & \checkmark & \checkmark & \checkmark \\
\bottomrule
\end{tabular}
\end{table}

\begin{figure}[tbp]
\centering
\includegraphics[width=0.99\linewidth]
{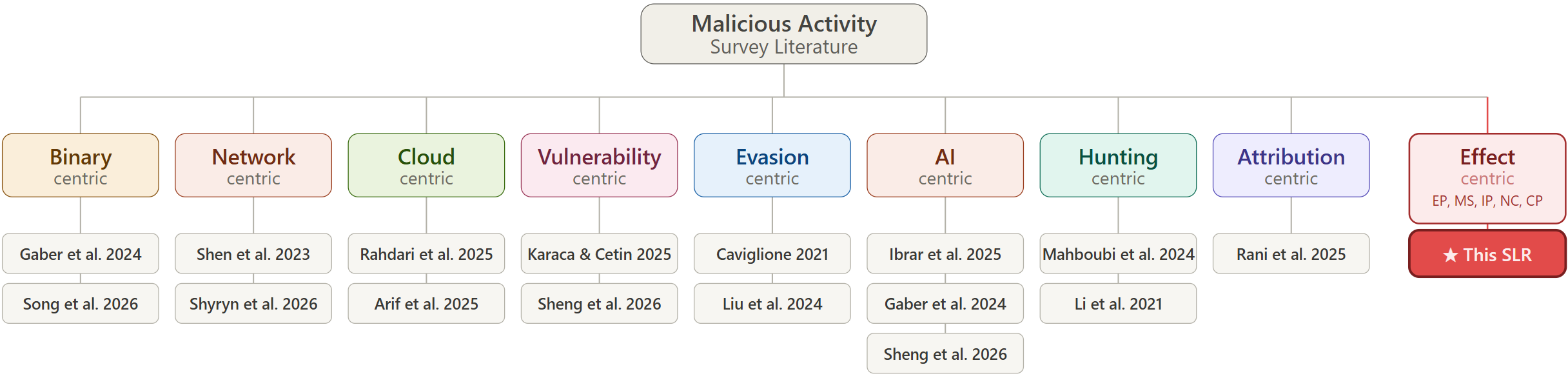}
\caption{Taxonomy of malicious-activity survey literature by analytical orientation.}
\label{fig:taxonomy-tree}
\Description{Taxonomy of malicious-activity survey literature grouped by analytical orientation.}
\end{figure}

Figure~\ref{fig:taxonomy-tree} groups prior surveys by analytical orientation. Surveys centered on specific areas provide deep coverage within the specific domain. Shen et al.~\cite{ShenEncrypted2023} show that encrypted-traffic analysis remains sensitive to traffic manipulation and to changes in protocol and network conditions, and some features, such as packet order, timing, and direction are superficial. Shyryn et al.~\cite{ShyrynSDNDL2026} find that deep-learning defenses for software defined networking are largely attack specific and depend on the dataset, and that most studies examine threats to individual network components in isolation. Song et al.~\cite{SongRansomwareCsur2026} distinguish peripheral ransomware indicators from more fundamental malicious behavior such as encryption. These studies provide substantial depth within their respective domains, but do not systematically connect evidence across the multiple observable layers traversed by a modern intrusion.

AI centric surveys examine artificial intelligence as both an offensive and defensive capability. Ibrar et al.~\cite{IbrarAIPowered2025} show how generative AI can accelerate polymorphic malware, phishing, and evasion while also supporting anomaly detection and automated response. Gaber et al.~\cite{GABERCsur} instead examine the AI malware-detection pipeline and identify feature quality, obfuscation, anti-analysis, and limited datasets as major constraints on generalization. Together, these surveys highlight the increasing sophistication of detection models while also exposing their dependence on the features through which malicious activity is represented.

Evasion centric reviews examine stealth, fileless execution, and evolving tradecraft. Caviglione et al.~\cite{Caviglione-2021} highlight the shift from signature-based toward behavioral and ML-based detection while identifying susceptibility to evasion, poisoning, and data limitations. Liu et al.~\cite{LIUCOSE2024} focus more specifically on fileless attacks, showing how memory-resident, registry-based, and LotL activity shifts detectable evidence from conventional disk artifacts toward runtime system traces. These studies demonstrate why detection based primarily on recognizable artifacts becomes increasingly fragile as attacker behavior evolves.

Cloud and vulnerability centered surveys provide another perspective. They organize security around privacy mechanisms, architectural controls, operational tooling, zero day threats, or source code vulnerabilities \cite{RahdariDCC2025,CloudNativeSec2025,Zero-day-SLR-2025,LLM-Vulns-SLR-2026}. Although these works expose important runtime, identity, network, and configuration concerns, their primary unit of analysis is the deployment environment, defensive mechanism, or vulnerability rather than the observable effects produced across an intrusion.

A complementary and adjacent group organizes security evidence around the investigation task or its representation. Threat hunting, provenance, and attribution surveys respectively emphasize analyst workflows, causal system representations, and threat actor oriented Tactics, Techniques and Procedures (TTP) evidence \cite{MAHBOUBIThreatHunt-2024,LiProvenance2021,RANI-SLR-2025}. Provenance based work is partly relevant because it captures causal relationships among processes and system objects rather than relying solely on isolated artifacts. Nevertheless, these surveys are primarily concerned with how evidence is hunted, represented, or attributed rather than with identifying which system effects remain necessary for an attack to achieve its objectives.

Despite these different orientations, prior surveys converge on the observation that reliable detection needs evidence that does not depend on how a specific attack is built. Examples include threat-independent signals \cite{Caviglione-2021}, provenance and runtime effects \cite{LIUCOSE2024,LiProvenance2021}, genuine features that generalize to unseen malware \cite{GABERCsur}, and core malicious behaviors such as ransomware encryption \cite{SongRansomwareCsur2026}. The common thread is that malicious activity must still produce certain system effects even when the implementation or delivery method changes. Robustness therefore depends not only on the detection model but on whether the evidence is something the attack must produce, and on whether it is collected where the attacker cannot suppress it.

However, these necessary system effects have not been adopted as the primary organizing principle of prior surveys. Existing reviews remain structured predominantly around threat classes, detection pipelines, individual data sources, deployment domains, or analyst workflows. This review instead organizes the literature around the five observable classes, EP, MS, IP, NC, CP EP, and examines how strongly detection evidence is grounded in effects an attack must produce, rather than in surface level correlates of how previously observed attacks happened to appear. This perspective enables the review to compare otherwise separate detection paradigms through a common question: \emph{how invariant is the evidence on which detection depends?}

\section{Review Methodology}
\label{sec:methodology}
This survey systematically identifies and analyzes state-of-the-art methods and challenges for malicious activity and intrusion detection. It follows the systematic review process established in our prior survey of AI based malware detection~\cite{GABERCsur}. That process combines structured searching of three bibliographic databases with a targeted supplementary strand for emerging threats, governed by explicit inclusion and exclusion criteria and a cap on grey literature. The present review retains that structure and extends it in two ways. It adds a screening stage assisted by Claude OPUS 4.8 Thinking maximum effort, and a structured quality appraisal for sources below the top tier. The research questions, search strategy, criteria, screening process, and data-extraction scheme are described below. The full search strings, the quality-appraisal rubric, the per-database pre-filter, and the screening artifacts are provided as supplementary material for independent audit and replication. The main focus is Windows environments. A limited number of Android, Linux, and Internet of Things (IoT) studies are included where they present novel approaches.
 
\subsection{Search Strategy}
We searched the ACM Digital Library, IEEE Xplore, and Scopus using structured queries combining terms for malicious activity, intrusion and threat detection, machine-learning methods, and the six search strata targeted by this review. Searches were restricted to English language publications from 2020 onward and were executed on 18 May 2026 and the results are shown in Table \ref{tab:screening-funnel} and the full search strings, result counts, and retrieval details are provided in the supplementary material~\cite{corpus2026}.

\subsection{Inclusion and Exclusion Criteria}
\label{sec:inc-ex-criteria}
Studies were eligible if they reported quantitative evaluation of a detection or analysis technique, specified the observables and their collection method, and addressed at least one of six search strata: fileless and LotL execution, credential abuse and cloud exploitation, malware, network intrusions, Advanced Persistent Threat (APT) activity, or software supply chain compromise. Eligible sources included peer-reviewed journals, CORE A/A* security conferences, and other venues passing structured quality appraisal. Studies were excluded when they lacked a detection component, data-source or feature description, quantitative evaluation, or a methodological contribution beyond applying established classifiers to standard benchmarks. Selected attacker-side proofs of concept, forensic cases, and measurement studies were retained when they characterized an observable, collection vantage, or evasion surface. Complete inclusion and exclusion criteria and the quality-appraisal rubric are provided in supplementary material~\cite{corpus2026}.

\subsection{Screening Process}
\label{sec:screening-process}

Pre-filtering removed non-article documents, records shorter than 8 pages, and cross-database duplicates, reducing 5,562 retrieved records to 3,198 for screening. Claude OPUS 4.8 Thinking maximum effort was used only as a structured screening assistant under continuous human oversight where borderline cases were manually verified\cite{CassellKelsie2025Aoas,SujauMasood2025ADMP}. Implementation details, model version, decision schema, and the audit trail are reported in the Screening Protocol and Audit Trail supplementary material~\cite{corpus2026}.

\subsection{Corpus Overview}
Of the 3,198 screened records, 501 were retained after screening across the three systematic databases. Five additional targeted, grey, or specialist sources brought the total to 506 reports entering full-text assessment, of which 63 were excluded on full reading as out of scope, leaving a coded corpus of 443 studies. Table~\ref{tab:screening-funnel} summarizes the screening stage. The per-reason screening flow and the full-text eligibility breakdown are given in the supplementary material~\cite{corpus2026}.

\begin{table}[ht]
\centering
\scriptsize
\captionsetup{justification=centering, skip=4pt}
\caption{Screening funnel across the three systematic bibliographic databases.}
\label{tab:screening-funnel}
\begin{tabular}{lrrrr}
\toprule
\text{Stage} & \text{ACM DL} & \text{IEEE Xplore}
& \text{Scopus} & \text{Total} \\
\midrule
Records retrieved
& 1,385 & 1,134 & 3,043 & 5,562 \\
Removed pre-screening
& 355 & 772 & 1,237 & 2,364 \\
\midrule
\text{Submitted to screening}
& \text{1,030} & \text{362}
& \text{1,806} & \text{3,198} \\
Excluded at screening
& 880 & 298 & 1,519 & 2,697 \\
\midrule
\text{Included}
& \text{150} & \text{64}
& \text{287} & \text{501} \\
\text{Include rate}
& \text{14.6\%} & \text{17.7\%}
& \text{15.9\%} & \text{15.7\%} \\
\bottomrule
\end{tabular}
\end{table}

Malware detection dominates the corpus, followed by network intrusion and encrypted traffic. Fileless activity, software supply chain compromise, and credential abuse are less represented. This imbalance is examined further in Section~\ref{sec:results}.

\subsection{Data Extraction and Classification Scheme}
\label{sec:classification-scheme}
Each retained paper was coded in a DOI-keyed master tracker along the six dimensions shown in Figure~\ref{fig:classification-scheme}, the full coding is included in the supplementary material~\cite{corpus2026}. The attack-technique category records \emph{what} is detected, whereas the observable class records \emph{what evidence} is used. Grounding is central to the review's analysis, and its distribution across observable classes is used to examine the divergence between research density and necessity grounding in Section~\ref{sec:synthesis}.

\begin{figure}[h]
  \centering
  \includegraphics[width=\textwidth]{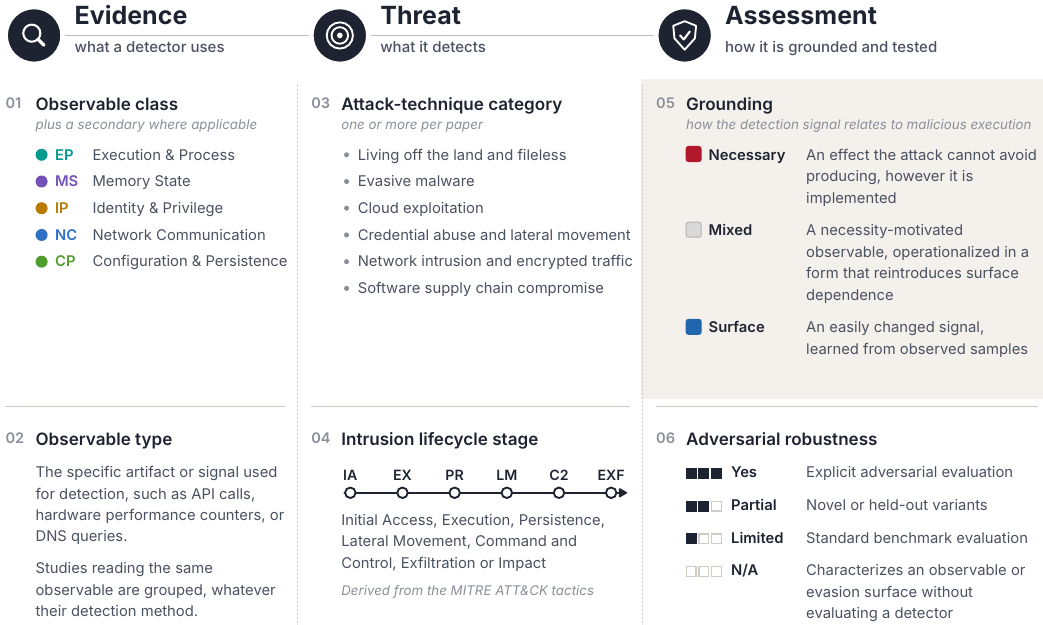}
  \caption{Classification scheme applied to each retained paper. Lifecycle stages follow the MITRE ATT\&CK tactics~\cite{strom2018mitre}}
  \label{fig:classification-scheme}
  \Description{Classification scheme applied to each retained paper.}
\end{figure}

\subsection{Synthesis Approach}
\label{sec:synthesis-approach}
Given the volume of the coded corpus ($n = 443$), the results and synthesis in Sections~\ref{sec:results} and~\ref{sec:synthesis} cites representative works for each finding rather than every contributing paper. A paper is discussed where it directly exemplifies the pattern, finding, or limitation under consideration, and the depth of discussion reflects the evidential weight it carries. The complete annotated corpus is available as supplementary material~\cite{corpus2026}.

The search strata in supplementary material Table S1 record how the corpus was retrieved, not how it is analyzed~\cite{corpus2026}. The results are organized by the threat categories and 5 observable classes in Figure~\ref{fig:diverse-threats}. The two schemes differ in two deliberate ways. APT was kept as a search stratum so that multi-stage campaign literature was captured, but it is not a synthesis threat category, because an APT combines existing techniques. Its studies are reassigned to the categories their campaigns use, and analyzed under the observable layers their stages surface in. Cloud exploitation was searched together with credential abuse and lateral movement, since the three co-occur heavily in retrieval, but in synthesis it stands as a distinct attack surface centered on the control plane and identity layer.

\section{Results}
\label{sec:results}

\begin{figure}[htbp]
  \centering
  \includegraphics[width=\textwidth]{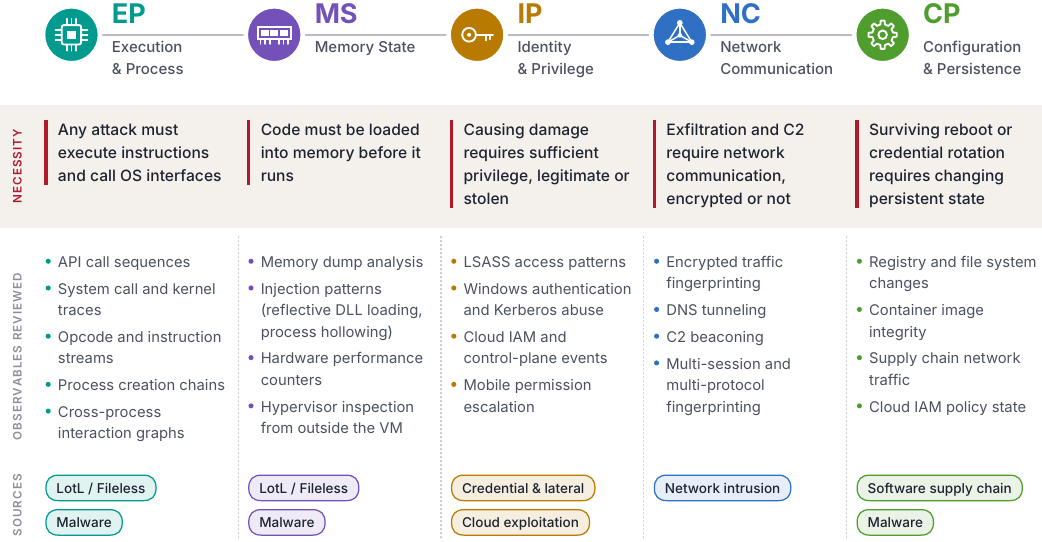}
  \caption{The five observable classes, covered in Sections~\ref{sec:exec-process}--\ref{sec:config}.}
  \label{fig:obs-classes}
  \Description{The five observable classes}
\end{figure}

This section is organized around the 5 observable classes shown in Figure~\ref{fig:obs-classes}, following the primary observable used for detection rather than the attack technique detected. Approaches that operate at the same observational layer share collection challenges, evasion pressures, and robustness limitations, whatever threat they target. Attack techniques and their varying implementations therefore appear within each class as the context that motivates the choice of observable rather than as the organizing principle.

Each observable class table groups the cited studies by observable and gives their typical collection vantage and grounding. The cited studies are representative exemplars, so each table's grounding counts describe the exemplars rather than the whole class. The full per-paper catalog for all 5 classes is provided as supplementary material~\cite{corpus2026}.

\subsection{Execution and Process Observables}
\label{sec:exec-process}

\begin{table}[htb]
\centering
\scriptsize
\setlength{\tabcolsep}{4pt}
\caption{EP studies grouped by observable, with collection vantage and the Necessary/Mixed/Surface grounding counts.}
\label{tab:exec-anchor}
\begin{tabularx}{\textwidth}{%
  >{\raggedright\arraybackslash}p{4cm}
  >{\raggedright\arraybackslash}p{2.4cm}
  >{\raggedright\arraybackslash}X
  >{\raggedleft\arraybackslash}p{1.4cm}
}
\toprule
\textbf{Observable group} &
\textbf{Studies} &
\textbf{Typical collection vantage} &
\textbf{N\,/\,M\,/\,S} \\
\midrule
 
Dynamic API/ System call sequence &
\cite{Ruggia2024DroidDungeon, Scofield2020MalDoc, Huang2026MAMBA,
Tang2025DTDroid, Amer2026GraphShield, Jing2022Ensila, Li2022APIIntrinsic,
Zhu2024XDeepMal, Smiliotopoulos2026, Ring2021ALAD} &
Sandbox / in-guest (ring~3); VM introspection or kernel probe (ring~0/$-1$) at the anti-evasion end &
2\,/\,1\,/\,7 \\
\addlinespace[3pt]

Static features &
\cite{Smith2020MindTheGap, Zhang2020APIGraph, Chow2023DriftForensics,
Daoudi2022DrebinDive, Shi2020VAHunt, Sun2023AMM, Cao2022RottenApples,
Sun2025WasmGuard, Wu2025MalScan, Ponte2025SLIFER, Erdemir2025SCORE} &
Static file at rest &
0\,/\,3\,/\,8 \\
\addlinespace[3pt]
 
Instruction and opcode streams &
\cite{Lin2024ExecOrder, Lan2026GAEDM, Gaber2025Alpha, Gaber2025Peekaboo, Zhang2021SDGNet, Khan2024Multi2D} &
Static disassembly; dynamic binary instrumentation (ring~3), evasion defeating at the anti-analysis end &
2\,/\,2\,/\,2 \\
\addlinespace[3pt]
 
Process and provenance graphs &
\cite{Huang-SAGA-2026, Anubis-APT-2022, APTHunter-2023,
Akbar2023Provenance, Amaru2025RAPID, Starink2025BehaviorNets, cryptbot-2025} &
Kernel audit log (ring~0); user-space process monitoring (ring~3) &
1\,/\,4\,/\,2 \\
\addlinespace[3pt]
 
Process-injection primitives &
\cite{DiPietro2025Injection} &
Dynamic binary instrumentation, cross-process (ring~3) &
0\,/\,1\,/\,0 \\
\addlinespace[3pt]
 
Hardware and physical execution signals &
\cite{Pan2022Explainable, Zhou2021HPCCautionary, Cosson2021Sentinel,
Pham2021ObfuscationRevealed} &
On-chip counters (ring~0); off-device and contactless &
0\,/\,2\,/\,2 \\
\addlinespace[3pt]

Command-line, script, and event-log telemetry &
\cite{Onal2025EventLogs, Lanka2024HoneypotLLM, Barr-Smith2021,
Zhu2026, Fu2025PowerShell, Hendler2020AMSI} &
Native OS logging; log ingestion; connection-path proxy; scripting-engine interface (ring~3) &
0\,/\,2\,/\,4 \\
\addlinespace[3pt]
 
Order-free dynamic behaviour sets &
\cite{Lima2023NGAV, deLima2024JSNGAV, Lo2026LOTLhunter, kimmel-2021, Mudgerikar2020EdgeIDS} &
In-guest sandbox or host telemetry (ring~3); on-device client with edge-server aggregation &
0\,/\,1\,/\,4 \\
\addlinespace[3pt]
 
Anomalous and edge observables &
\cite{Guri2023Cloudoscope, Guarascio2022Favicon, kirat2018deeplocker} &
Cross-environment differential; static carrier; attacker-side PoC &
0\,/\,1\,/\,2 \\


\bottomrule
\end{tabularx}
\end{table}

Every attack technique in this review, however it is written, implemented or delivered, converges on one requirement. For anything to happen on a target, instructions must be executed by the processor. The necessary execution of instructions by the processor is not an incidental trace of an attack, it is the attack. This makes EP the one layer where the argument for an unavoidable observable is strongest in principle, and the layer against which the review's central questions press hardest. If any observable is grounded in what an attack cannot avoid doing, it should be grounded here. However, the corpus does not bear that expectation out.

Execution and process is the densest class in the review. As Table~\ref{tab:exec-anchor} shows, 5 of the cited exemplars ground detection in an effect the attack cannot avoid, 17 reach a mixed grounding, and 31 use surface features of previously observed malicious activity. The class is at once the most populated and, at its core, among the least grounded in necessity.

\subsubsection{The dense and surface centre.}

The two largest groups in the class, dynamic API and System call sequences and Static features, are grounded almost entirely in resemblance to previously observed samples. The recurring approach starts from a signal the attack cannot avoid, then reads it at a distance from the system actions behind it so that only resemblance remains. This happens in four distinct ways.

The first moves the decision from what individual calls do, to patterns among them learned from past samples. Li et al.\ break each API call into its category, action, and the object it operates on, then model how the calls relate to one another. Removing any of these layers lowers detection, and short runs of adjacent calls contribute most~\cite{Li2022APIIntrinsic}. Amer et al.\ collapse a trace into learned transition probabilities between semantic clusters, but the clusters are fit separately to malware and benign software, so the same call falls into different groups depending on which class it was clustered from~\cite{Amer2026GraphShield}. Zhu et al.\ reach the same place from the explanation side, locating a trained Transformer's decision in a short multi-call fragment whose removal flips the verdict, so a sample that withholds the fragment under the emulator, or performs it in an activity the run never reaches, looks benign~\cite{Zhu2024XDeepMal}.

The second recasts the observable as an image, whose spatial information come from the layout rather than from the order or flow of execution. Tang et al.\ concatenate the raw bytes of a behaviour report and a traffic capture and frequency-map them into a grayscale image for a convolutional network~\cite{Tang2025DTDroid}. Khan and Nauman start from the instructions themselves, the operand stripped opcode sequence of a disassembled Windows executable, then fold it into a two-dimensional plane whose width is a tuned hyperparameter, and the features they link to malicious code appear only at particular widths, so the model weights properties of how the sequence was folded~\cite{Khan2024Multi2D}. At the far edge, Guarascio et al.\ read a steganographically hidden payload from the bits of a carrier image without decoding or executing it, so the signal fingerprints one embedding technique and the payload's encoding rather than anything the concealed attack does~\cite{Guarascio2022Favicon}.

The third scores a graph of calls as topology. Wu et al.\ weight sensitive APIs by their centrality in a static function call graph~\cite{Wu2025MalScan}, and Zhang et al.\ apply spectral graph convolution to a directed, frequency-weighted graph of API transitions from a sandbox trace~\cite{Zhang2021SDGNet}. Both read calls as graph shape several steps removed from the system actions, and that shape changes without the behaviour changing. Zhang et al.\ discuss that inserting nodes and edges defeats graph learners, and in Wu et al.\ a call indirection obfuscation that multiplies nodes and edges collapses some single centrality models, though the ensemble largely holds.

The fourth reads the file at rest. Across work on static features, performance relies on implementation specific artifacts rather than behaviour~\cite{Smith2020MindTheGap,Daoudi2022DrebinDive,Chow2023DriftForensics}. Sun et al.\ (2023) exploit this directly, degrading eight Android detectors by planting features in code that never runs, which the authors discuss that dynamic analysis would expose~\cite{Sun2023AMM}. WebAssembly bytes and server-side scripts are read the same way~\cite{Sun2025WasmGuard,Erdemir2025SCORE}. Erdemir et al.\ argue that a script's abstract syntax tree survives the renaming that defeats signatures. The invariance holds for renaming, but the tree is still the threat actor's implementation, and the control-flow reshaping the authors themselves list would change it. The raw bytes fused at each node, which renaming does alter, and a cap on tree size leave further routes that are treated only as sources of error. Ponte et al.\ find the same gap one step earlier, in collection, where an emulated behavioural trace that should be unaffected by functionality preserving changes to the file shifts with them, and even across repeated runs of the same sample~\cite{Ponte2025SLIFER}.

\subsubsection{The necessity grounded exceptions.}

The necessity grounded results share a structure. They identify a property the attack cannot alter while still preserving function, and show that the property, not a surface feature, can carry the detection signal.

Execution order is the nearest the sequence groups come, and it shows where the line falls. Lin et al.\ keep the execution order of the control flow graph, which benign code injected around the malware leaves intact. Against two functionality preserving injection attacks their order preserving representation held evasion to about 15\%, while structure based baselines reached 28\% to over 99\% under the stronger attack~\cite{Lin2024ExecOrder}. However, order itself is not forced. Huang et al.\ show that reordering calls preserves function yet raises the false-negative rate of competing sequence models more than inserting calls does, and that splitting calls across processes degrades every model they test~\cite{Huang2026MAMBA}. This suggests that execution order resists padding but not reshaping. Lan et al.\ anchor detection to what API hashing must do whatever its code looks like. The routine has to read the export names of a loaded library and map each to a unique hash, and their framework verifies that flow by taint analysis rather than matching the routine's syntax~\cite{Lan2026GAEDM}.

A dependency between arguments holds where order does not. Starink et al.\ observe that an injection technique must transmit a payload into a victim process and trigger its execution, which binds the calls involved through shared arguments, whatever the order of independent steps. The handle opened must be the handle used to allocate and write, and the address that control is transferred to, must fall inside the region allocated~\cite{Starink2025BehaviorNets}. An ablation shows that the dependency, not the calls themselves, carries the signal. Matching on call presence, then on presence with order, then on order with the cross-call argument constraints, only the last separates injection from background activity on a system-wide trace. Di Pietro et al.\ generalise the workflow to three memory primitives over congruent address ranges, allocate, write, and execute, each realised by a class of equivalent APIs, and detect injection from the co-occurrence of at least two. This catches implementation variants that exact API matching misses, and flagged injection that mainstream sandboxes missed in a fifth of the samples~\cite{DiPietro2025Injection}.

Necessity can also come from the benign side. Scofield et al.\ note that a document viewer does only a few things, reading, parsing, and rendering, so its legitimate behaviour can be listed, and any malicious payload that runs must act outside the list. Because the viewer's actions vary randomly between runs, for example in temporary file names, the list stays finite only once near identical actions are merged. With that merging, a few dozen benign documents capture almost all of the viewer's normal behaviour, and a malicious document then triggers around a hundred times more actions outside the list than a benign one~\cite{Scofield2020MalDoc}.

From the static side, Shi et al.\ reach a partial necessity argument. Android's component lifecycle forces any app-virtualisation engine to wrap unregistered plugin components in manifest-registered stubs, which their engine detection recovers without error. However, encrypting the stub name in code breaks the match. Further, the maliciousness verdict, falls back on avoidable loading strategy features~\cite{Shi2020VAHunt}. Cao et al.\ show the limit of anchoring on platform APIs at all, since malicious payloads need not use the sensitive APIs many Android detectors rely on, and payloads such as on device cryptomining execute through simple mathematical operations with no distinctive call~\cite{Cao2022RottenApples}.

One result inverts the direction of the others. Gaber et al.\ ground on what evasive malware cannot avoid doing in order to hide~\cite{Gaber2025Peekaboo, Gaber2025Alpha}. To behave differently under analysis a sample must first interrogate its environment. Defeat the evasions and the instructions the processor executes are the ones the sample runs on a real target, because obfuscation changes the bytes at rest but not what executes. Their framework spoofs the return values of known anti-analysis probes so the sample proceeds to its real behaviour, then captures the executed assembly, system calls, and network traffic. The vantage holds only against the probes the framework instruments and patches. Unknown anti-instrumentation and anti-virtualization techniques would defeat it, and a sample that deletes the instrumented parent after handing off to a child escapes the trace.

The exceptions locate necessity in the signal rather than the vantage, and the hardware-counter evidence shows why the distinction matters. Zhou et al.\ sampled performance counters on bare metal and wrote them to storage the sample could not modify~\cite{Zhou2021HPCCautionary}. However, detection weakened when test programs were unseen in training, false discovery stayed above 20\% across repeated cross-validation, and a benign program with ransomware added left every classifier unable to separate it from the original. The counters measure how the processor runs code, not what the code does, and no counter can show who owns the encryption key. A vantage the attacker cannot reach cannot compensate for a signal that is not discriminative.

\subsection{Memory State Observables}
\label{sec:memory}

\begin{table}[htbp]
\centering
\scriptsize
\setlength{\tabcolsep}{4pt}
\caption{Memory-state observables by group.}
\label{tab:memory-anchor}
\begin{tabularx}{\textwidth}{%
  >{\raggedright\arraybackslash}p{4cm}
  >{\raggedright\arraybackslash}p{2.4cm}
  >{\raggedright\arraybackslash}X
  >{\raggedleft\arraybackslash}p{1.4cm}
}
\toprule
\textbf{Observable group} &
\textbf{Studies} &
\textbf{Typical collection vantage} &
\textbf{N / M / S} \\
\midrule

Pre-extracted memory features, offline
& \cite{Kalimumbalo-2025, landman-2025, Togacar2026Barcode,
Maniriho2024MeMalDet, Mystakidis2026XAIMem, Hossain2024ObfMem}
& Public feature table; alert-triggered kernel dump (ring~0, in-band)
& 0 / 0 / 6 \\
\addlinespace[3pt]

VM-external / hypervisor memory dump
& \cite{Panker2021LinuxMemory, Panker2024MinCloud, Lashkari2025MalNetMem}
& Hypervisor-level acquisition (ring~1)
& 0 / 2 / 1 \\
\addlinespace[3pt]

Hardware performance counters
& \cite{Kadiyala2020HPC, Ghanei2021Hardware}
& On-chip PMU registers (below OS); in-band profiler at the weak end
& 0 / 2 / 0 \\
\addlinespace[3pt]

RAM-dump memory state, offline parse
& \cite{Lyles2022MemImage, Lang2025LLMMemForensics}
& Host-side RAM dump, Volatility extraction
& 0 / 1 / 1 \\
\addlinespace[3pt]

Opcode stream from process memory
& \cite{Li2026MemoryOpcodeGenes}
& Memory image during sandboxed execution
& 0 / 1 / 0 \\
\addlinespace[3pt]

Own-collected multi-type memory features
& \cite{Sihwail2021Memory}
& Host-side end of run dump of sandboxed guest
& 0 / 1 / 0 \\
\addlinespace[3pt]

CPU power consumption, side channel
& \cite{Li2024ZeroDfender}
& On-board current/voltage sensors, physically off-CPU
& 0 / 1 / 0 \\
\addlinespace[3pt]

LSASS memory-read patterns
& \cite{AhFatLSASS2020}
& Windows ETW kernel instrumentation (ring~0), production telemetry
& 1 / 0 / 0 \\
\addlinespace[3pt]

TEE / enclave side-channel footprint
& \cite{Zhang2021SGXBouncer}
& Out-of-enclave host vantage, enclave memory hidden by hardware
& 0 / 1 / 0 \\
\bottomrule
\end{tabularx}
\end{table}
Reflective library injection, process hollowing, shellcode execution, and in-memory scripting share one goal. They run malicious code without leaving it on disk where static analysis or file system monitoring can inspect it. Because fileless malware avoids writing an executable to disk, its code must reside in memory while it runs, which makes memory one of the few places it cannot avoid appearing. However, which memory artifacts reveal it remain open to evasion. But the evasion has a hard ceiling set by the memory model of every modern operating system. Code cannot execute without first being allocated into a readable and executable region, written into that region, and then given control. Each step is a call the operating system must mediate, and a sufficiently privileged observer cannot be prevented from seeing it. What is resident in memory is therefore closer to ground truth than any file or declared artifact. It holds code as it actually runs, after unpacking and decryption, rather than as it was stored or declared.

As Table~\ref{tab:memory-anchor} shows, of the 18 cited exemplar studies whose primary observable is memory, 1 grounds detection in a necessary system effect, 9 reach a mixed grounding, and 8 rest on a surface feature of previously observed malware. What separates them is distance from the live memory image, not proximity to the machine. That is, detectors built on a pre-extracted feature table learn the patterns of a fixed dataset, with no way to check whether those features reflect anything an attack must do.

\subsubsection{Pre-extracted features.}

The surface end of the class trains on pre-extracted features rather than on memory it collects itself. These detectors use the CIC-MalMem-2022 feature table or an equivalent forensic count vector, and their numbers are properties of that frozen benchmark rather than of anything an attack must do. Accuracy falls from 99.85\% on a random split to 98.82\% on 2020 malware and 94.08\% on 2021 malware at the same class ratio, and malware-class precision at a 10\% malware share drops from 0.89 to 0.82 between the two years~\cite{Maniriho2024MeMalDet}. The authors suggest the drop could be because of newer malware using more advanced mechanisms, which itself makes the point. If newer samples can step around these features, the features were tracking how earlier samples were built rather than anything the attack must do.

Mystakidis et al.\ test on an external target. A binary model that scores near the ceiling on the source dataset falls to 60\% on memory dumped from the authors' own testbed, and recovers only once the training data is matched to that target~\cite{Mystakidis2026XAIMem}. A detector that flags clean memory from a new host as malicious, and recovers only after retraining on labeled samples from that host, is reading the environment at least as much as the attack. The rest of the cluster shows the same pattern. Hossain and Islam report essentially perfect detection on the same table and present it as an advance over prior work, although earlier detectors on that table already exceed 99\%~\cite{Hossain2024ObfMem}. Kalimumbalo et al.\ and Landman and Nissim both find federated training close to a centralised baseline, but each simulates its clients by dividing a single pooled dataset~\cite{Kalimumbalo-2025,landman-2025}. Kalimumbalo et al.\ attribute the small gap to the data not being naturally partitioned, and Landman and Nissim describe random sampling from the pool as simulating non-identically distributed data, although random sampling gives every client the same distribution. These similar results therefore say little about federated detection when the data genuinely differs. To\u{g}a\c{c}ar re-encodes per-dump feature vectors as barcode images, whose fixed locator patterns belong to the barcode standard rather than to any process behaviour~\cite{Togacar2026Barcode}. In every case the detector learns whatever separates the samples it was given, rather than an effect the attack cannot avoid producing, so each result describes the dataset more than the attack.

\subsubsection{The grounded cases.}
Ah-Fat et al.\ read credential theft from the volume and count of bytes read from the LSASS process over a five-minute window. Any extraction of credentials from LSASS must traverse its data structures, whatever tool performs it, so the signal catches renamed and recompiled variants that defeat static detection~\cite{AhFatLSASS2020}.

Zhang et al.\ make an equally strong necessity argument, but their detector captures it only in part~\cite{Zhang2021SGXBouncer}. Conventional host analysis cannot read the interior of an Intel Software Guard Extensions (SGX) enclave. In the authors' threat model, malicious activity must therefore cross one of three interfaces, the shared cache hierarchy, the host's virtual memory, or enclave entry and exit. To locate a victim's data, a malicious enclave must scan much of the cache, because it does not know the victim's address mapping. To find usable gadgets, it must read the host's executable pages, because address-space randomisation hides their location even when the same developer wrote both. To redirect host control flow, it must either write host memory or exit the enclave to a non-standard address. The detector, however, reads these effects through thresholds tuned to 7 known attacks, so a new attack still crosses one of the interfaces but can move a signal the thresholds were never set for.

\subsubsection{Vantage versus signal.}
Most of the class sits between these ends, with a collection vantage that reaches toward the live memory image but a signal still grounded in resemblance to the training samples. These papers treats vantage as an explicit design choice, because the fileless and evasive malware it targets is built to find and disable an in-guest observer. Several detectors therefore collect state from outside the guest or below the software layer, through hypervisor acquisition, guest freezes and host-side dumps, or off-chip sensors~\cite{landman-2025,Panker2021LinuxMemory,Lashkari2025MalNetMem,Sihwail2021Memory,Li2024ZeroDfender}. However, a vantage that malicious activity cannot tamper with does not necessarily improve the signals grounding. The features read from it still reduce to the named libraries or family regularities of the training set, so an attacker could defeat detection by changing those features, not the vantage~\cite{Sihwail2021Memory,Lashkari2025MalNetMem,Lyles2022MemImage}.

\subsection{Identity and Privilege Events}
\label{sec:identity}

\begin{table}[htbp]
\centering
\scriptsize
\setlength{\tabcolsep}{4pt}
\caption{Identity-and-privilege observables by group.}
\label{tab:identity-anchor}
\begin{tabularx}{\textwidth}{%
  >{\raggedright\arraybackslash}p{4cm}
  >{\raggedright\arraybackslash}p{2.4cm}
  >{\raggedright\arraybackslash}X
  >{\raggedleft\arraybackslash}p{1.4cm}
}
\toprule
\textbf{Observable group} &
\textbf{Studies} &
\textbf{Typical collection vantage} &
\textbf{N / M / S} \\
\midrule

Cloud tenant VM behaviour
& \cite{YangVM2026}
& Cloud provider VM telemetry, out of band from guest
& 1 / 0 / 0 \\
\addlinespace[3pt]

Cloud account-compromise audit
& \cite{ShahEnterprise2020}
& Cloud control plane, out-of-band from endpoint, forensic
& 0 / 1 / 0 \\
\addlinespace[3pt]

Static permission manifest
& \cite{SHARMEEN-2020}
& Static manifest parsing, out of process, no runtime agent
& 0 / 1 / 0 \\
\addlinespace[3pt]

Host principal-activity logs
& \cite{Mehmood2023Privilege}
& In-host activity records, in-band, same trust boundary
& 0 / 0 / 1 \\
\addlinespace[3pt]

Credential-stuffing / authentication events
& \cite{rabzeljcreds2025}
& Distributed honeynet, passive perimeter logging and out of band
& 0 / 0 / 1 \\

\bottomrule
\end{tabularx}
\end{table}

Credential-based attacks have two steps. Harvesting extracts credential material from a host, as in LSASS dumping, and abuse replays it through pass-the-hash, Kerberos ticket abuse, cloud IAM exploitation, or credential stuffing. Acting under a stolen identity, the attacker's activity is authorised and blends into legitimate authentication. What the attacker cannot avoid is that identity and privilege operations are enforced, not merely observed. Every authentication, token validation, privilege check, and role assumption passes through the operating system's reference monitor or the cloud control plane, so none can succeed without being recorded.

Of the five exemplar studies in Table~\ref{tab:identity-anchor}, one grounds detection in a necessary system effect, two reach a mixed grounding, and two rely on surface feature correlates. Identity and privilege is the least-studied class in this review, the primary observable in only six studies, and where it is studied the vantage-versus-signal gap is at its sharpest. The cloud control plane and kernel-level instrumentation are tamper-resistant at collection, yet what they record is an authorised action, which looks like any other.

\subsubsection{The grounded cases.}

The one necessity-grounded detector in the class ties its signal to a precondition of the attack. Yang et al.\ observe that a side-channel attack in a multi-tenant cloud requires the attacker's virtual machine to share a physical host with the victim's, and achieving this forces the attacker to create and release many short lived virtual machines to probe placement~\cite{YangVM2026}. Removing the probing lowers the chance of co-residence, so the signal belongs to the technique rather than to a particular attacker or environment. However, the probing can be slowed, and an attacker who probes gradually dampens the signal and still succeeds.

Shah et al.\ give this section's clearest example of the gap between vantage and signal~\cite{ShahEnterprise2020}. Every login is recorded in the provider's audit log, which the attacker cannot avoid, and the authors flag logins that depart from the user's usual locations and devices. Some confirmed compromises went undetected, and in most of those the attackers had logged in from locations the user already used. The logins were recorded, but the features read from them showed nothing unusual. A vantage the attacker cannot avoid, paired with a signal the attacker evades by blending in, is the characteristic result of this class.

\subsubsection{Static and downstream observables.}
Two observables sit at or past the enforcement boundary without reaching necessity. Sharmeen et al.\ build features from the permission request profile from Android manifests and show that the volume and category of requested permissions separate malware from benign, an observable an app abusing the permission system cannot avoid writing to~\cite{SHARMEEN-2020}. The grounding has a limit the paper does not test where an app can minimise its declared permissions and route capability through inter-component communication, leaving the manifest profile benign.

Mehmood et al.\ detect insider privilege escalation from host user-activity logs in the CERT dataset~\cite{Mehmood2023Privilege}. The observable is downstream of the enforcement decision, not at it. The detector never sees the request or the grant, only the activity that tends to accompany misuse, so it learns the behaviour of CERT’s scripted insiders rather than the act of escalating. However, an insider who copies little, works normal hours, and uses no removable media does not produce the signal under investigation, because the signal is not directly tied to low level escalation evenets. The in-host vantage compounds the gap where the activity logs are written by the same systems an escalated attacker can change, a collection-integrity problem that is not addressed.

\subsubsection{Credential reuse at the authentication boundary.}
Rabzelj and Sedlar measure credential stuffing in the wild, pairing a large corpus of leaked credentials with a year-long honeynet that recorded authentication attempts~\cite{rabzeljcreds2025}. Most of what was observed was low effort automation. Attack passwords overlapped little with leaked databases but heavily with standard wordlists and default credential lists. Further, the tightly clustered timing from a single scripting library suggested the traffic was scripted. That does not mean leaked credentials go unused. A honeypot has no real users, so it sees only generic guessing. It cannot observe an attacker trying a specific person’s leaked password against that person’s real account, or what happens after such a login succeeds. The authors acknowledge this gap. Lanka et al.\ turn the same boundary into a cleaner signal, flagging any production login that reuses a credential or source address seen on a co-deployed honeypot~\cite{Lanka2024HoneypotLLM}. 

\subsection{Network Communication Observables}
\label{sec:network-comm}

\begin{table}[htbp]
\centering
\scriptsize
\setlength{\tabcolsep}{4pt}
\caption{Network-communication observables by group.}
\label{tab:network-anchor}
\begin{tabularx}{\textwidth}{%
  >{\raggedright\arraybackslash}p{4cm}
  >{\raggedright\arraybackslash}p{2.4cm}
  >{\raggedright\arraybackslash}X
  >{\raggedleft\arraybackslash}p{1.4cm}
}
\toprule
\textbf{Observable group} &
\textbf{Studies} &
\textbf{Typical collection vantage} &
\textbf{N / M / S} \\
\midrule
 
Encrypted/ content agnostic flow statistics
& \cite{Jia2026Malcom, Piskozub2021MalPhase, Niktabe2024DoH,
  Khalid2025HybridFS, Dina2023FS3, Pastor2020Cryptomining}
& Passive out-of-band capture at a gateway or edge
& 0 / 0 / 6 \\
\addlinespace[3pt]
 
Connection state and alert sequences
& \cite{Alahmadi2020BOTection, Javed2023PRISM}
& Passive port-mirror span, signature-IDS alert stream
& 0 / 0 / 2 \\
\addlinespace[3pt]
 
Cross-flow/ interaction structure
& \cite{Fu2024HyperVision, Fu2022STGraph, Shi2025TransGraphNet,
  Jia2026DawnGuard, Meng2025IIT, Liu2023M3F, Duan2024CTGNN}
& Passive gateway or perimeter capture, flow reassembly, payload
  not inspected
& 0 / 5 / 2 \\
\addlinespace[3pt]
 
Packet ordering and message timing structure
& \cite{Fu2021Whisper, Halder2020COIDS}
& Middlebox on a port-mirror span, in-vehicle CAN bus monitor at a
  receiving node
& 0 / 2 / 0 \\
\addlinespace[3pt]
 
DNS resolver-response features
& \cite{Alorainy2025Blackhole}
& Resolver / sinkhole response metadata, out of band from client
& 0 / 1 / 0 \\
\addlinespace[3pt]
 
Reputation and registration metadata, upstream
& \cite{Desmet2021Premadoma, Lalouani2020MuSeR}
& Top-level domain registry at registration time, external
  threat-intelligence feeds at firewall or resolver
& 0 / 0 / 2 \\
\addlinespace[3pt]
 
Anonymized overlay, darknet, and honeypot vantages
& \cite{Dodia2022Tor, Nader2022NATBots, Anwar2022RecentYear}
& Client side passive capture, one way network telescope, honeypot fleet
& 0 / 0 / 3 \\
\addlinespace[3pt]
 
Cloud native network intrusion
& \cite{farzaan-cloud-2025, Yoon2025ServiceMesh}
& Cloud perimeter, per-Pod sidecar proxy
& 0 / 0 / 2 \\
\addlinespace[3pt]
 
Aggregated detector outputs, no native collection
& \cite{Xu2026MarkerFusion}
& Upstream detector verdicts consumed as opaque labels
& 0 / 0 / 1 \\
\addlinespace[3pt]
 
Feasible/constrained adversarial evasion
& \cite{Chernikova2022FENCE}
& Attack \& defense on flow-connection and domain classifiers,
  no native capture, operates on extracted flow/ domain features
& 0 / 1 / 0 \\
\addlinespace[3pt]
Self-propagation fan out profile
& \cite{Ongun2021Portfiler}
& Passive out of band capture at the network edge, port aggregated
  connection logs
& 1 / 0 / 0 \\

\bottomrule
\end{tabularx}
\end{table}

C2, botnet coordination, and data exfiltration have migrated to TLS and encrypted DNS, precisely to defeat payload inspection, and Domain Generation Algorithms (DGA) rotate infrastructure faster than blacklists can be updated. What none of these evasions can suppress is that communication must occur. Packets traverse infrastructure, connections open and close, and flows carry duration, volume, timing, and directionality that encryption does not remove. That metadata is what this class primarily reads. The premise it rests on, that an attack must communicate, is unavoidable but coarse, where it establishes that a flow exists, not that the flow is malicious.

Table~\ref{tab:network-anchor} shows 1 of the exemplar studies grounds detection in a necessary system effect, 9 reach a mixed grounding, and 18 rely on a surface feature correlate. Necessity increases as the features and detector moves from the content of a single flow toward the communication pattern across many flows that coordinated activity cannot avoid. Yet almost every detector that uses a pattern still identifies malicious traffic from previous examples rather than grounding it in what coordination requires. The class therefore sits at mixed grounding almost everywhere, reaching necessary grounding where the signal is the wide remote probing that a self-propagating attack cannot reduce without also reducing its spread. The collection vantage is the class’s strongest point. Passive capture out of band from the host is tamper resistant by construction, since a compromised endpoint cannot suppress what a mirror or a network tap records. Its one persistent weakness is the one encryption imposes, that is the vantage sees the shape of a flow, not its content. 

\subsubsection{The densely studied centre.}
Most detection in this class reads a feature of flow content or flow statistics. The recurring approach is to compute flow-level features from captured traffic, such as packet and byte counts, protocol and flag fields, and timing statistics, and to separate malicious from benign flows with a trained classifier. Statistical detection of DNS over HTTPS (DoH) tunnelling~\cite{Niktabe2024DoH}, malware detection and family classification from bidirectional flow statistics~\cite{Piskozub2021MalPhase}, and IoT intrusion detection from few labels~\cite{Dina2023FS3} all use a similar approach. In each, the signal is tied to the traffic in the training capture and to the sandboxes, testbeds and tools that produced it.

Two push back against the surface by different routes. Jia et al.\ push the content-agnostic signal to the byte level, where the header and leading payload bytes of each flow's first packets are used~\cite{Jia2026Malcom}. In DawnGuard this representation is reused, with the timing and topology of a host's concurrent flows, and detect within the first fifth of a flow, noting that the leading payload bytes still expose TLS handshake fields such as extensions and the server name~\cite{Jia2026DawnGuard}. The handshake must occur, but its distinguishing content is the client implementation's choice. Piskozub et al.\ drop destination addresses from the feature set, reasoning that a classifier weighting them would not hold up once a variant rotates infrastructure~\cite{Piskozub2021MalPhase}.

Several use a feature selection method over the pre-extracted columns of a public benchmark~\cite{Khalid2025HybridFS}, a fusion model that consumes upstream detector verdicts as opaque labels~\cite{Xu2026MarkerFusion}, and a cloud framework trained on benchmarks~\cite{farzaan-cloud-2025}. The signal is a more a property of the benchmark, or of other detectors, not of the attack.

\subsubsection{Grounding in cross-flow structure.}
The detectors that come closest to necessity start from one observation. An attack is rarely a single flow. Beaconing, brute-forcing, flooding, and exfiltration involve repeated or structured exchanges, and the way flows relate to one another, who contacts whom, how often, in what bursts, is something a single encrypted flow conceals but a population of flows does not. A lone flow can be seen as a projection of a larger pattern the attacker operates within, which suggests the discriminating signal may lie in cross-flow structure rather than in any per-flow statistic. Taken together, this suggests that the unit of analysis, whether individual flows or the whole population, can matter as much as the choice of model.

Three papers carry the argument furthest. HyperVision builds a graph whose vertices are addresses, or groups of addresses, and whose edges are individual long flows or aggregated groups of similar short flows, each carrying the distributions of packet lengths, arrival intervals and protocols. It detects malicious activity as anomalous interaction structure without parsing payloads or protocol fields, so the same detector applies to encrypted and plaintext traffic~\cite{Fu2024HyperVision}. An entropy model shows that the graph retains more per-packet information than sampled flow records such as NetFlow or event logs such as Zeek, and nearly as much as storing every packet. ST-Graph reaches the same structure from the gateway, reassembling TLS streams into a host-server graph. Even with every per-stream feature stripped, its spatio-temporal embedding beats baselines that use all features on precision and false positives~\cite{Fu2022STGraph}. Shi et al.\ make the premise explicit, flows sent concurrently to accomplish a coordinated task, form bursts that attackers cannot easily obfuscate, unlike the features of any single flow~\cite{Shi2025TransGraphNet}. In all three papers, the structure is learned from current captures, as labelled examples in ST-Graph and TransGraphNet and as deviation from background traffic in HyperVision, and the evasions each considers alter single flows, through forged TLS fingerprints, perturbed packet lengths or injected benign flows, while leaving the interaction structure largely intact. 

Other studies in the group show how general this structure is. Meng et al.\ build a model to identify decentralized applications from their traffic, and using packet-length sequences alone it also classifies 23 classes of malicious TLS traffic, as do several baselines~\cite{Meng2025IIT}. The structure that identifies an application serves equally well to identify malicious traffic. Liu et al.\ aggregate related DNS, HTTP, and TLS sessions into a per-family Markov chain, whose non-DNS states are the protocol and the rounded byte counts sent and received~\cite{Liu2023M3F}. Duan et al.\ carry flow statistics on the edges of a continuous-time graph and give the class's clearest test on unseen entities. On traffic from addresses absent in training, a static-graph baseline's detection rate falls by 16\%, while their model holds its performance~\cite{Duan2024CTGNN}.

\subsubsection{Premises near necessity.}
A second set of detectors starts from something closer to a forced effect, the order of events or a bot's need to keep communicating, but leaves the decision to a boundary fitted to past traffic, which keeps each at mixed rather than necessary grounding. Whisper makes the sharpest argument~\cite{Fu2021Whisper}. Its signal is the frequency content of a flow's per-packet sequence of lengths, protocols and inter-arrival gaps, and it shows, under a Gaussian model of that sequence, that  summarising it into flow statistics loses information roughly in proportion to its length, whereas the frequency-domain representation loses only a bounded amount. That is a real claim about what the representation keeps, though not that an attack must produce any particular sequence~\cite{Fu2021Whisper}. Alahmadi et al.\ model the sequence of connection states in fixed windows of a host's flows~\cite{Alahmadi2020BOTection}. They argue that a bot cannot scan, spam, or flood without emitting bursts of connections, and observe that its attempted, rejected, established, and reset states are more varied than benign use produces. That is, because the signal reads connection outcomes rather than content, it survives encryption. However, while both premises are closer to forced than most flow features, each decision still rests on a per-window distribution learned from training traffic, so a shift in the benign baseline, not the attacker, could move the signal. Javed et al.\ read the ordered alerts a signature engine emits and infer which multi-stage campaign is underway, and how far it has progressed. However, it uses per-campaign hidden Markov models, inheriting the engine's blindness to anything it does not already fire on and to any packet the system chose not to sample. Collection adds a further complication, since alerts gathered from distributed zones over links of different latency arrive out of order, an error introduced by the collection topology rather than by any attacker, which the authors correct with a reordering window~\cite{Javed2023PRISM}.

\subsubsection{The necessary case, and surface signals with unusual vantages.}
One detector ties its signal to an effect the attacker cannot reduce without slowing its own spread. Ongun et al.\ observe that self-propagating malware cannot spread without remotely probing a large number of machines, because the reach of the campaign is the reach of its probing, whether the malware is a worm, an IoT botnet, or self-spreading ransomware~\cite{Ongun2021Portfiler}. The signal is deliberately coarse, a per-port aggregation of border connection logs keyed on the footprint that wide probing leaves. That is, spikes in previously unseen external destinations, surges of failed connections, and short connections that receive no bytes. What sets the work apart is an evasion evaluation the class mostly lacks, against an attacker who slows probing up to 128-fold or reuses previously visited destinations to defeat the highest-weight feature. For both, evasion carries a cost, since flattening the footprint means probing slower or narrower, which throttles the propagation the detector exists to catch. However, the decision is still scored against a learned benign baseline, with weights fitted on a labelled WannaCry variant, and any spread that stays inside the network never crosses the border the logs record.

The remaining studies contribute through vantages the rest of the class does not use. Desmet et al.\ move the signal upstream of all traffic based approaches, to the registration record a domain must submit before it resolves, and detect bulk malicious campaigns at registration time from inside the top-level domain registry, a position only the registry holds~\cite{Desmet2021Premadoma}. The signal reflects how bulk campaigns are currently cheapest to run, and the authors observe attackers adapting to it in deployment. Lalouani and Younis correlate the reputation of the addresses, domains, and URLs in a request rather than scoring each alone, on the argument that these observables are tied to one another, though the signal still rests on the intelligence feeds that mark infrastructure as known-bad~\cite{Lalouani2020MuSeR}. Three further vantages read only unsolicited or scoped traffic. Anwar et al.\ characterise the honeypot alert surface, unsolicited by construction and so unusually clean of benign activity, but blind to any intrusion already inside a network~\cite{Anwar2022RecentYear}. Nader and Bou-Harb read unused darknet address space, where every arriving packet is unsolicited, and infer Mirai-infected bots behind Network Address Translation (NAT) from header fields alone~\cite{Nader2022NATBots}. On Kubernetes, Yoon et al.\ place a sensor beside each service instance so a baseline can be learned per service rather than globally, adding a cross-instance consistency check~\cite{Yoon2025ServiceMesh}.
HERE
\subsection{Configuration and Persistence Observables}
\label{sec:config}

\begin{table}[htbp]
\centering
\scriptsize
\setlength{\tabcolsep}{4pt}
\caption{Configuration and persistence observables by group.}
\label{tab:config-anchor}
\begin{tabularx}{\textwidth}{%
  >{\raggedright\arraybackslash}p{4cm}
  >{\raggedright\arraybackslash}p{2.4cm}
  >{\raggedright\arraybackslash}X
  >{\raggedleft\arraybackslash}p{1.4cm}
}
\toprule
\textbf{Observable group} & \textbf{Studies} & \textbf{Typical collection vantage} & \textbf{N / M / S} \\
\midrule
Whole system runtime provenance, causal graph & \cite{Cheng2024Kairos} & Kernel level host audit streamed off-box to a separate analysis process, ETW, CADETS, THEIA, SystemTap, \& audit framework within the trusted computing base & 1 / 0 / 0 \\
\addlinespace[3pt]
Supply chain package code structure, static, ordered or reachability & \cite{Zhang2025Cerebro, Yu2024Maltracker, Froh2023Differential} & Repository side static analysis of the published package, call graph, AST, or version diff \& pre-execution & 0 / 2 / 1 \\
\addlinespace[3pt]
Supply-chain package manifest and capability delta, static \& surface & \cite{Ohm2022MalPkgML, Sejfia2022Amalfi, Ladisa2023CrossLang} & Repository side static analysis of the package archive at rest \& no installation & 0 / 0 / 3 \\
\addlinespace[3pt]
Model artifact deserialization code & \cite{Zhao2024MalHug} & Out of band repository mirror \& static deserialization, pre-load & 0 / 1 / 0 \\
\addlinespace[3pt]
Browser extension manifest and metadata & \cite{Rosenzweig2026} & Marketplace registry scrape and metadata API, static AST, pre-execution & 0 / 1 / 0 \\
\addlinespace[3pt]
PE/ DLL file static structure & \cite{Anthi2023CLS, Yevsikov2026DLLicious} & Static PE or DLL parsing, file at rest, out of band, pre-execution & 0 / 1 / 1 \\
\addlinespace[3pt]
Office document VBA project stream and compiled P-code, static & \cite{Ahmadi2024PCode} & Static extraction from the document at rest with Olevba source keywords, P-code dump, out-of-band, pre-execution, no document execution & 0 / 0 / 1 \\
\addlinespace[3pt]
File hash identity, static on-disk state & \cite{Novak2024Backup} & In-guest backup agent (ring~3), whole-file hash vs known-good baseline, pre-detonation & 0 / 0 / 1 \\
\addlinespace[3pt]
Runtime file and registry operations at autostart locations & \cite{Aslan2022FileRegistry} & In-guest dynamic capture on a clean snapshot (ring~3) & 0 / 0 / 1 \\
\bottomrule
\end{tabularx}
\end{table}

A persistent threat has to survive reboot and credential rotation, and to do that an attacker must modify some element of system state that persists across those events. That modification is the signal this class rests on. Any change to the registry, a scheduled task, or a package manifest is a write to managed state that the configuration layer records, and an attacker cannot persist without leaving it. The write is, by definition, a durable artifact.

The grounding this premise implies should be a strong one, since the requirement is close to unavoidable, yet necessary grounding is almost absent, the widest gap in the review between how unavoidable an effect is and how rarely detection uses it. As Table~\ref{tab:config-anchor} shows, of the 14 exemplar studies in this class only one reaches necessary grounding. Five reach a mixed grounding and eight rely on surface features of previously observed malicious activity. For most of the class the limit follows from reading a static artifact for a latent capability. The capability an attack leaves in an artifact at rest is the same one ordinary software also leaves, for example an import it must declare, a sensitive interface its code must reach, or a hook that runs it at install or import. Obfuscation weakens even this, resolving imports at runtime or decoding the malicious payload only when it executes, is itself common in benign software, so neither the capability nor its concealment separates the two\cite{GABERCsur}. Reading the artifact statically can establish at most that a capability is present, not that it is being used maliciously.

The class is the least grounded in the review, yet its vantage is tamper resistant. Most detection reads the published artifact at rest and off the host, before anything installs or runs, a reading no compromised host can block or suppress. However, tamper resistance is only one dimension of a vantage. The same at-rest position sees only the static snapshot, blind to a payload assembled at runtime, fetched after installation, or unpacked from obfuscation.

\subsubsection{Vantage, from the marketplace to the guest.}
A malicious package, a poisoned ML model, or a deceptive extension is read as a published artifact at rest, on the repository or marketplace side, before any client installs or runs it~\cite{Zhang2025Cerebro,Yu2024Maltracker,Ohm2022MalPkgML,Sejfia2022Amalfi,Ladisa2023CrossLang,Zhao2024MalHug,Rosenzweig2026}. This is the most tamper resistant vantage in this review, outside every victim endpoint, so a repository operator can screen an artifact before it is downlaoded rather than after it is used. There is nothing in-guest to blind when there is no guest. However, it shares the limitation of static analysis that runs through the class. Where a payload assembled at runtime, fetched after install, or hidden behind obfuscation presents as a benign profile at rest. Two other detectors sit partly or wholly inside the guest, where a compromised host can interfere. Novak et al.\ run a traffic agent inside each virtual machine and, before each backup, rehash system files against a known-good baseline, which flags any unexpected change but covers only the files in that baseline~\cite{Novak2024Backup}. Aslan and Akin record file and registry operations at autostart, temporary, and system locations from inside a clean analysis guest~\cite{Aslan2022FileRegistry}. The dataset includes rootkits, which is described as hiding from the OS, and such malware could falsify those records.

\subsubsection{The runtime vantage.}
\label{sec:cp-runtime}
Kairos sits apart from the rest of the class on both grounding and collection vantage~\cite{Cheng2024Kairos}. Its signal is whole system data provenance, a streaming causal graph whose nodes are kernel objects, processes, files and sockets, and whose edges are the time stamped system events between them, recovered from host audit telemetry rather than from an artifact at rest. Where the at rest detectors stay off the victim host by reading the published artifact before any client runs it, Kairos takes its record from the host itself. Which is produced by the kernel's audit framework, that the authors place inside the trusted computing base, and whose output they assume intact. Consequently the vantage is tamper resistant only on the condition that the attacker cannot reach the kernel or the log. Further, what the at rest vantage cannot see, a payload assembled at runtime or fetched after install, is exactly what this runtime vantage records, because it captures the write, the execution and the network edge as they happen rather than inferring a latent capability from a file.

The grounding follows from the signal, and it is why Kairos closes the presence versus use gap that limits the others. A persisting intrusion cannot merely possess a capability, since to perform malicious activity on a host and persist it must execute the capability. In the campaign Kairos reconstructs, a payload is written to disk, executed with escalated privilege and used to fetch further payloads from a C2 host~\cite{Cheng2024Kairos}. Provenance records this causal chain, and what it separates is the causal structure the attack is forced to produce. The supporting evidence is a generalisation the surface grounded detectors do not show. With no attack signatures and a model trained only on benign activity, Kairos flags every attack time window across eight datasets, seven of them DARPA APT engagements, in which attack activity is as rare as less than 1 \% of events. No other member of the class shows comparable evidence, and the reason is the premise, since an intrusion cannot function and persist without producing such a causal chain.

\subsubsection{Necessity arguments and the dual-use ceiling.}
Five detectors target a property an attack cannot avoid, and all 5 arrive at the same ceiling. Each identifies a real or near necessity, then reads it through a static artifact in which the forced capability is indistinguishable from the same capability used benignly, that is the dual use. Maltracker builds detection on a reachability property, that malicious logic must reach a built-in sensitive interface, a network, encryption, process, file or system-information operation, and this reachability holds through indirection in wrapper libraries, since renaming a call cannot remove the built-in primitive it invokes~\cite{Yu2024Maltracker}. The ceiling is dual-use. A package that fetches a remote resource and writes it to disk reaches the same interfaces as a dropper that downloads and saves a payload, differing only in hostname and path, where more than a third of its detections of newly published packages were benign. MalHug grounds detection in a property of the serialisation format itself. Pickle and its variants execute code during deserialisation, so a malicious pickle-based model cannot run its payload without carrying one of the format's code triggering opcodes~\cite{Zhao2024MalHug}. It shows the clearest single measurement of the dual-use problem in the corpus. One call, the builtin that dynamically resolves an attribute, accounted for the large majority of flagged dangerous-API usage, yet inspection of its arguments found no malicious use, since benign code relies on the same call.

The version differential detectors reach the ceiling from a different direction. Froh et al.\ compare consecutive package versions and treat only newly introduced behaviour as signal, on the premise that a supply chain attack on an existing package has to inject a capability the prior version lacked~\cite{Froh2023Differential}. But that unavoidable change is operationalised as a change within a fixed list of behaviours, a curated proxy for the introduced capability rather than the capability itself, and one partly seeded from the malware used to evaluate it. Because those behaviours are dual-use, a benign version update introduces them too, and the detector flags at least one update in nearly half of the popular packages it scans. Sejfia and Sch\"{a}fer difference a lighter profile of what a package can do, and their change features use the case that only a version comparison catches, a long-established package that turns malicious in a single release~\cite{Sejfia2022Amalfi}. The discriminating additions, network access or an install script, are exactly what benign development routinely adds, so the delta is learned against a labelled corpus. The paper itself notes that a careful attacker can move the payload from an install script into the main code, which removes the install script signal and leaves only network access, a capability benign updates also add. Al-Lelah et al.\ read static header, section and import features of Windows PE files to detect malware that uses cloud services for C2, and among the most influential is a flag for HTTP networking functions in the Import Address Table~\cite{Anthi2023CLS}. 

\subsubsection{Surface-grounded static profiles.}

The remaining detectors read a static profile and rely on resemblance to labelled samples, where the dual-use problem is also visible. Cerebro abstracts a package into an execution-ordered sequence of read, transmit, encode, and execute operations, then learns that sequence from labelled malicious packages with a fine-tuned language model~\cite{Zhang2025Cerebro}. The same steps occur in benign code, and the authors trace many of their false positives to packages that wrap a REST interface and so read and transmit data. In deployment, 82\% of Cerebro's flags on the Python Package Index and 64\% on npm were false positives. Ohm et al.\ read a coarse feature profile, install-script presence, dynamic evaluation, encoded blobs, size, and name similarity, each of which also appears in benign packages~\cite{Ohm2022MalPkgML}. The analysis in the paper illustrates this. They identify benign security research packages, proofs of concept that reuse malicious code without intent to harm, as syntactically almost indistinguishable from the malicious class, and once these are set aside the share of genuinely malicious packages among the multilayer perceptron's top fifty flags falls from 56 to 6\%. Ladisa et al.\ extend lightweight static detection across ecosystems using language-independent lexical and structural features~\cite{Ladisa2023CrossLang}. In an in the wild scan the approach detected dozens of previously unknown malicious packages, later removed by the registries. The authors note that an attacker could evade the models by mimicking benign features. Yevsikov and Nissim detect malicious Windows DLLs~\cite{Yevsikov2026DLLicious}. A DLL does not run by itself and executes only when one of its exports is called with the right arguments, so detonating it in a sandbox is unreliable and dynamic analysis is limited. The authors therefore rely on static features and test how well these generalise. Detection of withheld families ranges from near perfect down to single digits, strong where similar families remain in training and weaker along each axis of novelty they test. Ahmadi et al.\ extend static detection to Office documents with a sharp necessity premise~\cite{Ahmadi2024PCode}. VBA stomping leaves benign looking source in place and hides the malicious logic in the compiled P-code. When the host's VBA version matches, the interpreter runs that P-code directly, so it is what executes and cannot be removed without breaking the macro. This is a genuine necessity. However, the method reduces the instruction sequence to term-frequency scores over three-instruction windows, its top ranked feature by a wide margin is a source side keyword count rather than any P-code feature.

\subsubsection{Drift and adversarial evaluation.}
Two review wide patterns surface in this class. Concept drift degrades the static profiles here with no attack aimed at the detector, the extension classifiers degrading across a year of ecosystem change and the DLL detector's false positives climbing as packed benign samples and unseen packers enter the data~\cite{Rosenzweig2026,Yevsikov2026DLLicious}. Adaptive evaluation is scarce. The only attack built against a specific model in the class is a white box, feature space substitution against the PE feature detector~\cite{Anthi2023CLS}, and Kairos is tested only on a third-party mimicry dataset that proved incomplete~\cite{Cheng2024Kairos}. 

\section{Synthesis}
\label{sec:synthesis}

\begin{figure}[htb]
\centering
\includegraphics[width=0.99\linewidth]{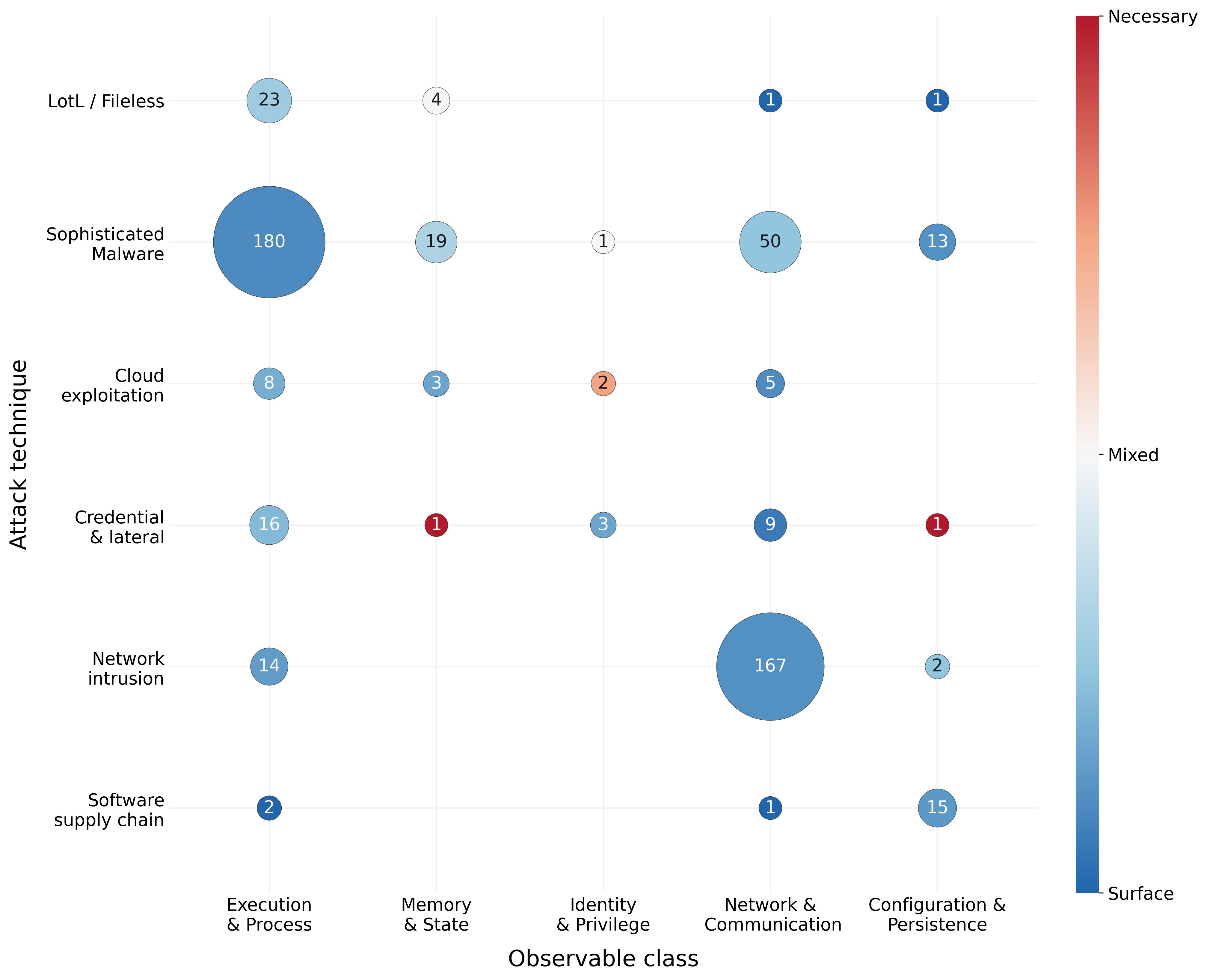}
\caption{Detection coverage against necessary grounding, by attack-technique category and observable class}
\label{fig:detection-coverage}
\Description{Detection coverage}
\end{figure}

Figure~\ref{fig:detection-coverage} maps the full 443 paper corpus across two independent dimensions, the density of detection research at each intersection of attack technique and observable class, and the degree to which that research grounds its observable in the necessary system effects an attack cannot avoid. Size and colour answer separate questions that a coverage count conflates, where the literature is concentrated and whether that concentration rests on durable foundations, and neither predicts the other. Any pairing is therefore possible. A large blue marker is a heavily studied intersection but grounded in what earlier implementations of malicious activity looked like. A small red marker is a sparsely studied intersection where detection is tied to a necessary property of the attack. A paper spanning several technique categories places one marker in each, so the counts sum to more than the number of distinct papers. 


\subsection{Distribution is uneven and does not reflect threat importance.}
\label{sec:finding-distribution}

The review is uneven along two axes, how much a class is studied and how well its detection is grounded. Effort concentrates in EP and NC and thins sharply across MS, IP, and CP, as Figure~\ref{fig:detection-coverage} shows, reflecting where collection infrastructure, public datasets, and benchmarking conventions are mature rather than the weight of these signals in malicious activity. The sharpest case is CP, whose observable is close to unavoidable, since any attack that survives a reboot or a credential rotation must modify some element of persistent state, yet it is among the most thinly studied classes. IP is thinner still by count, though its operations are just as enforced. The gap between how necessary an observable is and how heavily it is studied widens where the observable is most durable.

Grounding is uneven in the same way. Most work trains classifiers on features chosen because they separated past samples, so what they learn is a statistical pattern in that data rather than anything an attack must do. Where the reviewed studies test those patterns over time or against obfuscation, they break down, and adversarial manipulation is rarely tested at all. Work grounded in necessity is comparatively rare.

Further, what is prevalent in the wild diverges from where research concentrates. A year of internet-scale honeypot traffic is dominated by default-credential attempts, and its malware campaigns are mostly stealers and keyloggers~\cite{Anwar2022RecentYear}. Most networks flagged as malicious a decade ago are still active, and vulnerabilities disclosed as early as 1999 are still exploited. This suggests attackers do not abandon a technique because researchers and defenders have catalogued it.

Two forces sustain the patterns described so far. Research is drawn to where public data is available, so network papers land in the dense flow-classification region because the benchmarks are there, not because the flow observable is where their contribution lies~\cite{Khalid2025HybridFS,Dina2023FS3}. And when work does reach a thin class, it refines the existing reading rather than deepening its grounding. The supply chain detectors build on one another, adopting earlier feature sets, carrying them across ecosystems and ordering them into behaviour sequences, yet each refinement reads declared capability more finely and stops at the same dual-use ceiling~\cite{Zhang2025Cerebro,Yu2024Maltracker,Ohm2022MalPkgML,Sejfia2022Amalfi,Froh2023Differential,Ladisa2023CrossLang,Zhao2024MalHug}. In the reviewed corpus the gap is sharpest at the necessity grounded end, where a distinctive observable often has a single detector while the crowded classes hold many~\cite{Ongun2021Portfiler,Cheng2024Kairos,Starink2025BehaviorNets,AhFatLSASS2020}.

\subsection{Detection rests on relations between observables.}
\label{sec:finding-multiclass}
\begin{figure}[htbp]
\centering
\includegraphics[width=0.99\linewidth]{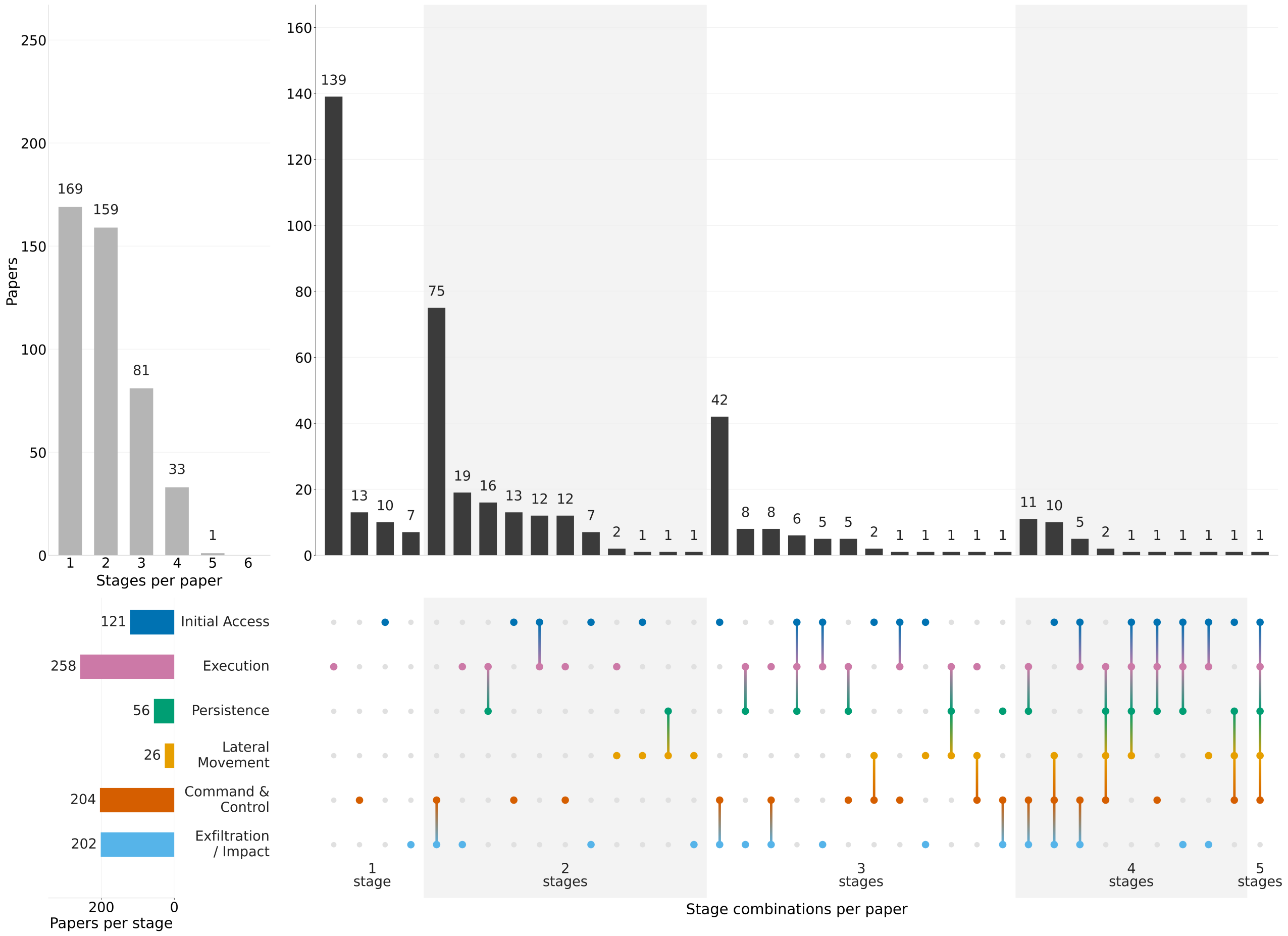}
\caption{Coverage of the attack lifecycle across the corpus, by individual stage and by the combination of stages each addresses.}
\label{fig:killchain-stages}
\Description{Killchain stages per paper}
\end{figure}

Every attack technique in Figure~\ref{fig:detection-coverage} is present in at least three observable classes with non-trivial coverage, which suggests that no single observable is sufficient to fully describe any attack technique. Execution and process is the most consistent observable class, present for every technique. Even cloud exploitation, which operates mostly through identity and control-plane events, still leaves execution traces in logs and container system calls. Network communication is second, covered by all techniques and substantially for 4 of the 6.

However, most papers address only one or two kill-chain stages, 38\% a single stage and another 36\% just 2, as Figure~\ref{fig:killchain-stages} shows. No detector covers the full 6 stage campaign, and a single paper reaches 5. Coverage is uneven across the stages themselves. Execution appears in 258 papers, C2 in 204, and exfiltration in 202, while persistence and lateral movement, the interior of a campaign, reach only 56 and 26. The most common profile is execution alone, in 139 papers, and the dominant multi-stage combinations are C2 with exfiltration, in 75, and initial access with C2 and exfiltration, in 42. Detection concentrates at the entry and exit of an intrusion and thins through the lateral movement and persistence that occur between them.

Where cross-class detection is forced by the technique, the pattern across the corpus is that the benign malicious distinction lives in the relation between observables rather than in any specific one of them. An authentication event alone does not characterise a credential attack, since the network-side client fingerprint, timing, and provenance are what separate automated tooling from genuine access~\cite{rabzeljcreds2025}. The APT illustration is the sharpest, and it shows the relation can be internal to one class. A benign tool can serve the attack and ordinary use alike, so a reverse shell or an exfiltration looks like a routine connection or copy~\cite{Akbar2023Provenance}, and the basis of provenance based detection is that only the surrounding flow of system events separates them~\cite{Akbar2023Provenance,Cheng2024Kairos}.

Detection repeatedly holds up better when signals are related, within a single class as well as across classes. Within NC, any single reputation signal is evadable, while correlating the reputation of IP, domain, and URL is argued to resist per-feature evasion~\cite{Lalouani2020MuSeR}. Within the EP class, the calls injection must make are not enough on their own, since matching on their presence, even with their order enforced, flags over half of benign applications, and only the argument dependency between them, the handle opened being the handle written, separates injection from ordinary activity~\cite{Starink2025BehaviorNets}. The same holds for static signals, where an app-virtualization engine and stealthy plugin loading are each benign alone and flagged only together~\cite{Shi2020VAHunt}. Where observables from different classes are used, the designs combine them into a single decision~\cite{Lanka2024HoneypotLLM,Zhang2021SGXBouncer,Lashkari2025MalNetMem}. MarkerFusion is the one explicit multi-verdict design, combining the outputs of separate NC and EP detectors rather than correlating the underlying signals~\cite{Xu2026MarkerFusion}. Even which single class reads an attack best shifts with the malware type, shown by a head-to-head comparison of the same samples from network flow and from memory, where backdoors are read best from memory and most other families from the network~\cite{Lashkari2025MalNetMem}.

\subsection{Detection granularity within the EP class substantially affects performance.}
\label{sec:finding-granularity}

The level at which the execution observable is analysed can matter more than the model that reads it. The strongest evidence is controlled. With the model held fixed, grouping system-call traces by application rather than scoring each alone improves detection for every architecture tested, by more than the gap between those architectures~\cite{Ring2021ALAD}, and in static code, coarsening API calls into semantic clusters slows concept drift across every classifier tested~\cite{Zhang2020APIGraph}. However, no single level is best. Where one event already carries the signal, event-level analysis can be enough. Many LotL command lines can be classified on their syntax alone, although as many again, such as network enumeration, are benign or malicious only in context~\cite{Zhu2026}. Most malicious PowerShell command lines likewise carry their code inline~\cite{Hendler2020AMSI}, and in process-level monitoring the order of processes shifts detection by only one to two points~\cite{kimmel-2021}. Where no single event is malicious on its own, wider structure helps. In the one benchmark that runs all three levels, graph-level analysis outperforms fixed windows, and windows outperform single events, though the systems differ in model as well as level and their authors caution that each one's own scoring makes the comparison only indicative~\cite{Huang-SAGA-2026}. 

Beneath that ranking, the right level is specific to the observable. It depends on how deeply the observable is analysed, on when it is sampled, and on how it is represented. In structural depth, the cleanest isolating experiment in the corpus moves the unit of analysis from the single call, to its order, to the dependency between calls, and only the dependency level separates injection from ordinary activity~\cite{Starink2025BehaviorNets}. However, depth helps only with abstraction, since relating a few abstract primitives by memory address catches implementation variants that exact dependency approaches miss~\cite{DiPietro2025Injection}. The unit must also span what the attack separates, since a malicious data flow split across separately triggered paths, recording on one event and sending on another, is benign in each half unless the analysis covers both~\cite{Cao2022RottenApples}. In terms of time, the discriminating moment is often not the first. Malware that stalls to outlast the sandbox analysis produces its distinctive events only once the timeout ends~\cite{Onal2025EventLogs}, a ransomware family is near chance in its first two minutes of instructions and fully separable in the third~\cite{Gaber2025Alpha}, and PowerShell is best read after deobfuscation, just before it runs~\cite{Hendler2020AMSI}. Consequently, when the observable is sampled matters alongside how deeply it is modelled. In representation, the question is not how much structure but which. A representation that keeps what an attack must preserve, the malicious code and its order or the resources each call acts on, resists evasions, while one built on what the attack can freely vary does not~\cite{Lin2024ExecOrder,Huang2026MAMBA}.

For some signals, no choice of granularity helps, because the limit is in the observable itself, not its resolution. A payload that fires only against its specific target leaves nothing to analyse at any level if it does not fire~\cite{kirat2018deeplocker}. The sharpest case runs the other way. The lowest level observable in the EP class, the hardware counter which sits beneath any system call, is still the wrong kind, recording how much work the processor did rather than what it did~\cite{Zhou2021HPCCautionary}.

\subsection{Collection vantage determines tamper resistance but is rarely treated as a design choice.}
\label{sec:finding-vantage}

Where an observable is collected determines how easily it can be suppressed, yet the corpus tends to the positions a privileged adversary most easily reaches and rarely defends the choice. User space collection, dominant in EP, falls to sufficiently privileged malware, kernel and host audit is harder to suppress but falls to kernel compromise, and passive network capture sits out of reach but reads only what the wire carries. The provenance detectors that rely on host audit do not argue the position but assume it, placing the logging mechanism in the trusted computing base~\cite{Anubis-APT-2022,APTHunter-2023,Cheng2024Kairos}. The assumption sits awkwardly, scoping specific types of tampering out of the threat model. The in-guest default recurs across the classes without substantial comment.

Tamper resistance is bought two ways. The first is depth, moving collection below the software the malware controls, to the hypervisor~\cite{Panker2021LinuxMemory,landman-2025,Starink2025BehaviorNets} or to hardware counters and on-board sensors~\cite{Kadiyala2020HPC,Li2024ZeroDfender}. Instrumentation around the process instead records evasion probes as behaviour~\cite{Gaber2025Alpha}. The furthest positions leave the device altogether, where no on-device agent exists to suppress or fingerprint the measurement~\cite{Ding2020DeepPower,Pham2021ObfuscationRevealed}. Some of this work argues the position, that an in-guest tool can be seen and disrupted by the malware it watches~\cite{Panker2021LinuxMemory,landman-2025}, that monitoring the sample cannot detect escapes fingerprinting~\cite{Starink2025BehaviorNets,Ruggia2024DroidDungeon}, or that an emanation off the device cannot be taken down even by a fully privileged sample~\cite{Pham2021ObfuscationRevealed}. Others simply assert that hardware is tamper-resistant or treats the collection point as interchangeable~\cite{Kadiyala2020HPC,Ghanei2021Hardware,Scofield2020MalDoc,Li2026MemoryOpcodeGenes}. Hendler et al.\ show the trade-off most plainly. They collect PowerShell at the scripting engine interface because it sees each script after deobfuscation~\cite{Hendler2020AMSI}. The interface runs inside the process it watches and can be disabled by the script itself, a bypass the paper leaves to dedicated detectors. They also note a few cases where obfuscation resolves only during execution, so the code reaches the interface still partly obfuscated.

The second route is position rather than depth. Collection sits structurally outside the host, so it needs no foothold there and no privilege gained on the host can reach it. The cloud service's own audit log is one instance, written by the provider rather than by anything on the endpoint~\cite{ShahEnterprise2020}. Supply chain detectors move furthest upstream, reading a published artifact before any client installs it~\cite{Froh2023Differential}, as does the registry that scores a domain before it enters the DNS zone file~\cite{Desmet2021Premadoma}. Honeypots and darknets carry only unsolicited traffic, at the cost of seeing nothing inside a compromised network~\cite{Anwar2022RecentYear,Nader2022NATBots}. A darknet is tamper-resistant by construction, but a honeypot only when its record sits outside the decoy. The position is adopted widely, in passive gateway and port-mirror capture~\cite{Jia2026Malcom,Jia2026DawnGuard,Fu2024HyperVision,Alahmadi2020BOTection,Dodia2022Tor} and in static analysis of the artifact at rest~\cite{Zhang2025Cerebro,Yu2024Maltracker,Zhao2024MalHug,Zhang2020APIGraph,Pantelaios2020UpdateDeltas,Shi2020VAHunt,Erdemir2025SCORE,Rosenzweig2026,Anthi2023CLS,Novak2024Backup}, but it is justified by, not disturbing what is being monitored, privacy, scale or ease of deployment without host agents, not by its resistance to tampering..

A tamper-resistant vantage, however, says nothing about whether its signal separates malicious from benign, and the two properties are independent. The cleanest proof reads an observable from an unusually strong position and still falls short. Zhou et al.\ record hardware counters on bare metal to a store the running sample cannot overwrite, and the signal still does not separate malicious from benign~\cite{Zhou2021HPCCautionary}. The same split recurs elsewhere, a collection point the attacker cannot easily suppress carrying a signal the attacker can defeat or that benign use shares~\cite{AhFatLSASS2020,Pan2022Explainable,Rosenzweig2026,Zhao2024MalHug}. Obfuscation is its sharpest form, since the artifact read at rest is the most tamper-resistant vantage of all and the one obfuscation defeats most completely~\cite{GABERCsur}. Memory images show both sides. A gap between the module list held in user space and the kernel maintained tree of the same mappings marks images of interest, though the detector that notes it summarises each record separately~\cite{Lyles2022MemImage}, and a snapshot that cannot be rewritten once taken still holds only what its parsers reach, so a resident sample whose indicators lie outside the chosen plugins is missed~\cite{Lang2025LLMMemForensics}. Integrity of collection and validity of signal are separate properties, yet the literature frequently conflates them, treating a hardware source as the better signal because it is harder to tamper with~\cite{Kadiyala2020HPC,Ghanei2021Hardware}.

Two bounds sit beneath the vantage hierarchy that no vantage choise resolves. The first is what the defender's own pipeline discards before the detector sees it, a loss owed to the design rather than the attacker. Provenance compression can merge away the exfiltration flows a system exists to detect~\cite{Akbar2023Provenance}, threat-aware sampling forwards only the traffic of devices ranked likely targets~\cite{Javed2023PRISM}, and a code representation can keep the API calls while discarding the user defined logic around them~\cite{Pantelaios2020UpdateDeltas}. The second is what a vantage structurally cannot see. A sandbox is blind to whatever a sandbox-aware sample withholds, a limit acknowledged across the corpus~\cite{cryptbot-2025,Huang2026MAMBA,Sihwail2021Memory,Onal2025EventLogs} but measured in only a few studies~\cite{DiPietro2025Injection,Guri2023Cloudoscope,Ruggia2024DroidDungeon}. Anti-analysis need not even target the sandbox. Three quarters of the Google Play malware examined gates its payload on a C2 command, which the operator can simply withhold until the analysis window closes~\cite{Cao2022RottenApples}, and a payload that unlocks only at its intended target shows nothing anywhere else~\cite{kirat2018deeplocker}.

\subsection{Signal-to-execution grounding is the least developed dimension across all technique categories.}
\label{sec:finding-grounding}
\begin{figure}[htbp]
\centering
\includegraphics[width=0.99\linewidth]{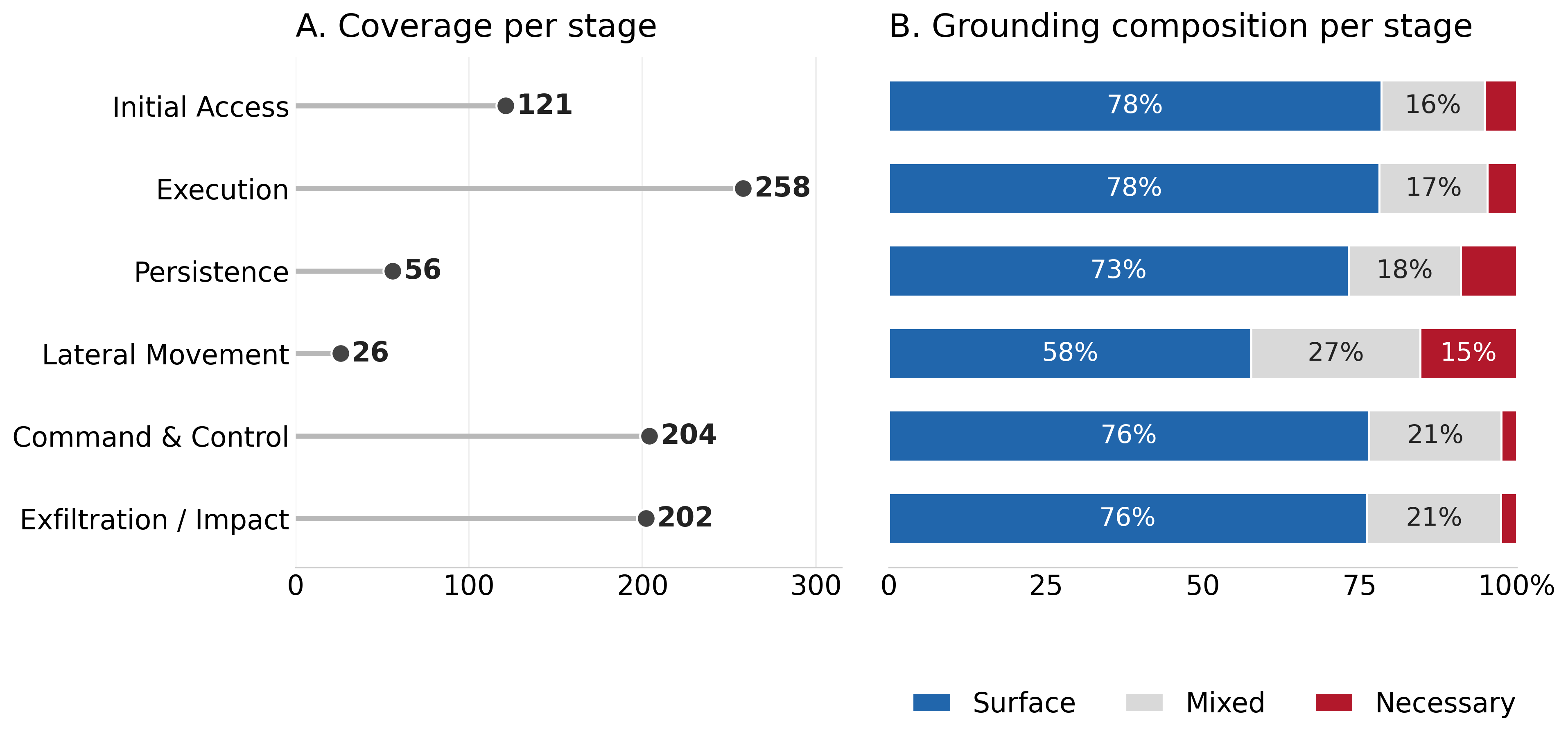}
\caption{Coverage grounding across the intrusion lifecycle}
\label{fig:killchain-coverage-grounding}
\Description{grounding-comparison}
\end{figure}

The majority of papers, in every observable class and at every kill chain stage, their detection rests on resemblance to earlier implementations of malicious activity, rather than grounding detection in the system actions an attack must perform (Figure~\ref{fig:killchain-coverage-grounding}). Persistence and lateral movement, the most thinly covered kill chain stages, carry the most necessity grounding, while execution, C2, and exfiltration stay majority surface despite their high coverage.

The necessity claims that hold, tie the signal to something an attack cannot avoid, and they cluster where the action is enforced by the OS. Credential theft must read LSASS memory whatever tool or process performs it~\cite{AhFatLSASS2020}, self-propagating malware must probe many hosts to spread~\cite{Ongun2021Portfiler}, a persisting intrusion must execute the causal chain that provenance records~\cite{Cheng2024Kairos}, injection forces a dependency between calls that share a handle~\cite{Starink2025BehaviorNets}, an emptied import table still forces a hash routine to exist~\cite{Lan2026GAEDM}, a payload in a document must act outside the viewer's finite legitimate behaviour~\cite{Scofield2020MalDoc}, and a sample that probes its environment must execute the probe~\cite{Gaber2025Peekaboo,Gaber2025Alpha}. Others with an equally strong premise land at mixed once operationalised, because the necessity is enforced through a specific list or a learned profile of one environment, for example, of enclave attack vectors~\cite{Zhang2021SGXBouncer} or of the APIs injection is known to use~\cite{DiPietro2025Injection}, so a novel primitive or a shifted baseline moves the signal. Necessity has to be shown rather than assumed, and proximity to the hardware is no substitute, as the counter beneath every system call shows in Section~\ref{sec:finding-vantage}.

More often the premise never becomes the signal. A detector starts from a real forced effect, a boundary the platform enforces~\cite{SHARMEEN-2020,Rosenzweig2026,Shi2020VAHunt,Mudgerikar2020EdgeIDS,Hendler2020AMSI}, a capability a package must carry~\cite{Froh2023Differential,Sejfia2022Amalfi,Yu2024Maltracker,Zhao2024MalHug}, the communication, structure, or ordering that malicious activity must produce~\cite{Dodia2022Tor,Liu2023M3F,Alahmadi2020BOTection,Pastor2020Cryptomining,Alorainy2025Blackhole,Anthi2023CLS,Fu2024HyperVision,Fu2022STGraph,Shi2025TransGraphNet,Fu2021Whisper,Javed2023PRISM}, or a physical effect of the hardware~\cite{Pan2022Explainable,Ghanei2021Hardware,Kadiyala2020HPC,Li2024ZeroDfender,Ding2020DeepPower,Pham2021ObfuscationRevealed,Halder2020COIDS}. It then reads that effect as a distribution fitted to past samples, one that drift, blending, pacing, or dynamic resolution can move. The remaining detectors rest on resemblance alone. They read the pre-extracted columns of a flow benchmark~\cite{Khalid2025HybridFS,farzaan-cloud-2025}, the opaque verdicts of other detectors~\cite{Xu2026MarkerFusion}, image re-encodings whose patterns belong to the encoding~\cite{Togacar2026Barcode,Tang2025DTDroid,Khan2024Multi2D}, or a carrier image's bitplanes rather than its hidden payload~\cite{Guarascio2022Favicon}. Generally, these studies read a genuine observable, some with nearly necessary features, but ground it only in resemblance to labelled samples. The grounding column of each observable class table counts them by observable group in Tables~\ref{tab:exec-anchor} to \ref{tab:config-anchor}.

Detection defined by resemblance measurably decays. Simple static features such as header metadata and byte counts already yield near ceiling benchmark scores, while behavioural generalisation to unseen families fails to beat a majority-class baseline~\cite{Smith2020MindTheGap}. Surface features also age with the sample population they track. Classifiers key on developer chosen strings such as component names and network addresses~\cite{Daoudi2022DrebinDive} and miss families that emerge after training~\cite{Chow2023DriftForensics}. Accuracy can collapse within a month~\cite{Nader2022NATBots}, and fall when tested on malware newer than the training data~\cite{Maniriho2024MeMalDet}, and degrades on a new host or unseen addresses~\cite{Mystakidis2026XAIMem,Duan2024CTGNN}. Detection grounded in resemblance ages with the samples it learned from, one reason to ground it instead in what malicious activity cannot avoid.

\subsection{Adversarial robustness evaluation is concentrated where it is least needed.}
\label{sec:finding-robustness}

Weak adversarial robustness is not confined to research detectors. Commercial antivirus advertising behavioural analysis misses LotL reverse shells and is bypassed by variants obfuscated after disclosure~\cite{Barr-Smith2021}. Evasion is not an edge case but the norm, present in the large majority of malicious samples across several measurement studies, enough for one to conclude that static analysis alone is no longer viable~\cite{galloro2022systematical,SHARMA2022,maffia2021longitudinalstudyprevalencemalware}. Yet the most consequential cases go untested, the payload withheld outside its target~\cite{kirat2018deeplocker} and the emerging AI-generated threat~\cite{checkpoint2026voidlink,voidlinkcloud2026}.

Even where evaluation exists, it rarely attacks the observable. Most robustness tests perturb around it, through drift, fixed transforms, or benign dilution~\cite{Fu2022STGraph,Shi2025TransGraphNet,Fu2025PowerShell,Zhang2025Cerebro}, or attack the classifier in feature space~\cite{Pan2022Explainable,Anthi2023CLS}. Where a functionality preserving attack is used, it usually adds to the observable, injecting benign code, traffic, requests, API calls, or pauses~\cite{Lin2024ExecOrder,Lalouani2020MuSeR,Li2024ZeroDfender,Fu2021Whisper,Fu2024HyperVision,Jing2022Ensila,Sun2025WasmGuard,Sun2023AMM}, and the results range from commercial engines bypassed by a few inserted features to detectors that lose only some accuracy when benign traffic is injected~\cite{Sun2023AMM,Sun2025WasmGuard,Fu2024HyperVision,Fu2021Whisper}. The few attacks that reshape the observable find real boundaries. Splitting ransomware across cooperating processes collapses a behavioural detector and defeats two academic systems and a commercial black box with no knowledge of their models~\cite{DeGaspari2020NakedSun}, process splitting is the obfuscation that degrades every sequence model most~\cite{Huang2026MAMBA}, and registrants who vary their details daily evade a registry's similarity model~\cite{Desmet2021Premadoma}. The one mimicry attack run against a necessity-grounded provenance detector was caught~\cite{Cheng2024Kairos}.

PortFiler is the instructive exception. It reads how widely and how fast self-propagating malware probes for new hosts, and both evasions it tests, probing slower or reusing hosts already visited, mean reaching fewer new victims, so the attacker cannot suppress the signal without throttling the spread itself, and its ensembles degrade gracefully where single model baselines collapse~\cite{Ongun2021Portfiler}. A detector keyed on the hash routine that API hashing forces likewise recovers mutated variants of the kind that evade commercial engines, though its variants are generated rather than adaptive~\cite{Lan2026GAEDM}. The literature generally shows resilience to noise and padding, but not to an adversary who reshapes the signal a detector is built on.

\section{Discussion}

The central argument of this review is simple. To achieve anything at all, malicious activity must take certain actions. Code has to execute, memory has to change, privileges have to be obtained, communication has to cross the network, and state has to be written to persist. Detection research instead mostly targets how earlier attacks were implemented, and this holds across every stratum we examined. That distribution is a latent fragility, not a methodological preference. Threat actors, increasingly AI-assisted, can re-implement an attack faster than a detector trained on earlier implementations can be retrained, whether through polymorphism, supply-chain compromise, environment-aware behaviour, or wholly new code, so those implementations age while the effect does not. Reactive detection learns each implementation after it appears and stays one step behind. Detection anchored to what an attack cannot avoid is based on what is invariant across implementations, a property of the objective rather than a signature of the past.

Reading the literature through the five observable classes also exposes a mismatch between how intrusions unfold and how they are modelled. Execution and network behaviour are each well studied alone, but how evidence in one connects to evidence in the other across the stages of a campaign is not. Real intrusions cross layers as a matter of course, and a detector anchored to one layer sees only the fragment that passes through it.

Grounding remains reachable for the techniques threat actors now favour. Living-off-the-land intrusions rely on legitimate tools rather than malware, yet their execution still forms the causal chain that provenance records. Process injection must still allocate, write, and transfer control across processes. Social engineering that ends in a stolen identity must still authenticate through the identity provider, and extortion by data theft alone must still read the data and move it off the network. AI accelerates and scales all four. That effect is often shared with benign use, so the detector must key on the structure the attack forces, the dependency, causal chain, or cross-layer relation, rather than on the effect's mere presence.

Vantage decides whether the effect is observed at all, and it faces two threats. Malware fingerprints sandboxes and emulated environments and withholds its genuine behaviour when it determines it is being analysed, so a collector the attacker can recognise sees only what the attacker chooses to show. A collector inside the layer the attacker operates in, such as an in-guest agent or an in-process interface, can also be disabled or its record falsified. Consequently, collection should sit in real execution on real machines and beneath the layer the attacker operates in. However, depth secures the record, not the signal, since a counter the attacker cannot touch can still carry the wrong kind of evidence, and a payload gated on its target or on a remote command is withheld from every vantage.

Three properties follow, the three the corpus is weakest on and the spine detection research should be built around. Detection should be grounded in what an attack cannot avoid doing, collected from a vantage the attacker cannot suppress, and evaluated against an adversary actively trying to beat it.

\section{Conclusion}
This review organised the literature around five classes of observable, execution and process traces, memory state, identity and privilege events, network communication, and system configuration and persistence, rather than around specific attack techniques. Organising the literature by the evidence detection uses rather than by the threat it targets exposes patterns that technique centric surveys cannot make visible.

Six findings emerge from the synthesis. Research coverage is uneven and tracks the maturity of collection infrastructure rather than threat importance. Identity and privilege, the layer that carries credential abuse and lateral movement, is the thinnest class in the corpus. Every attack technique category produces effects in more than one observable class, yet detection approaches remain largely confined to a single one. Multi-stage campaigns in particular distribute their effects across layers that are rarely correlated. Further, within the execution class, the granularity of analysis affects detection outcomes more than the choice of model, and sequential structure resists evasion that adds to execution but not evasion that reshapes it. At the same time where an observable is collected largely determines whether the attack can hide  or tamper with it, yet vantage is rarely framed as a design decision, and a vantage the attacker cannot reach still does not guarantee a discriminative signal. Grounding detection in effects an attack cannot avoid is the least developed dimension of the literature. Most approaches rest on how known attacks were implemented, and the minority grounded in necessity lies outside where research is densest. Adversarial evaluation concentrates on malware and network detection.

Consequently, these findings define the research gap this review surfaces. Detection already reaches every layer an intrusion crosses. What remains is to ground it, at each layer, in what the attack cannot avoid doing. This is not a case against surface detection, which remains effective against known and slowly changing threats, but a case for shifting the field’s focus toward the necessary effects as the cost of varying an implementation falls. AI is accelerating that fall, discovering, mutating and re-implementing attacks at machine speed and scale. The mapping contributed here is intended to enable that shift. By identifying the intersections that are thin, the layers that are unavoidable, and the observables grounded in necessity rather than implementation specifics, the review suggests where the work should begin.

\begin{acks}
This work is supported by the SIIT Young Researcher Grant under contract No SIIT2025-YRG-MG03.
\end{acks}

\bibliographystyle{ACM-Reference-Format}
\bibliography{sample-base}

\end{document}